\documentclass[fleqn,usenatbib]{mnras}

\usepackage{newtxtext,newtxmath}
\usepackage[T1]{fontenc}

\DeclareRobustCommand{\VAN}[3]{#2}
\let\VANthebibliography\thebibliography
\def\thebibliography{\DeclareRobustCommand{\VAN}[3]{##3}\VANthebibliography}

\usepackage{graphicx}	% Including figure files
\usepackage{amsmath}	% Advanced maths commands
\usepackage{epstopdf}
\usepackage{subcaption}
\usepackage{caption}
\usepackage{amsmath}
\usepackage{gensymb}
\usepackage[normal]{threeparttable}
\usepackage{calc}
\usepackage{pdflscape}
\usepackage{rotating}
\usepackage{afterpage}

\newcommand{\HI}{H\,{\sc i}}
\newcommand{\mhi}{$M_{\rm HI}$}
\newcommand{\ms}{$M_{*}$}
\newcommand{\fhi}{$f_{\rm HI}$}
\newcommand{\simba}{{\sc Simba}}
\newcommand{\simbac}{{\sc Simba}-C}

\title[MockKATs - A mock MIGHTEE-HI]{MockKATs: Comparing mock MeerKAT HI-21cm samples to MIGHTEE-HI galaxies}

\author[M. Glowacki et al.]{Marcin~Glowacki,$^{1,2}$\thanks{E-mail: marcin.glowacki@roe.ac.uk}
Romeel~Davé,$^{1,3}$
Mathieu~Perron-Cormier,$^{4}$
Kristine~Spekkens,$^{4}$
Kyle~A.~Oman,$^{5,6}$ \and
Nathan~Deg,$^{4}$
Koloina~R.~Rambeloson,$^{1}$
Filip~Huško,$^{7}$
Natasha~Maddox,$^{8}$
Anastasia~A.~Ponomareva,$^{9,10}$  \and
Joop~Schaye,$^{7}$ 
Maarten~Baes,$^{11}$
Evgenii~Chaikin,$^{5,7}$
Seoyoung~Lyla~Jung,$^{10}$
Michalina~Maksymowicz-Maciata,$^{8}$  \and
Alexander~J.~Richings,$^{12,13}$
Gauri~Sharma,$^{3,14,15,16}$
Amidou~Sorgho$^{17}$
\\
$^{1}$Institute for Astronomy, University of Edinburgh, Royal Observatory, Edinburgh, EH9 3HJ, United Kingdom\\
$^{2}$Inter-University Institute for Data Intensive Astronomy, Department of Astronomy, University of Cape Town, Cape Town, South Africa\\
$^{3}$Department of Physics and Astronomy, University of the Western Cape, Bellville, Cape Town 7535, South Africa\\
$^{4}$Department of Physics, Engineering Physics, and Astronomy, Queen's University, Kingston, ON, K7L 3N6, Canada\\
$^{5}$Institute for Computational Cosmology, Physics Department, Durham University, South Road, Durham DH1 3LE, United Kingdom\\
$^{6}$Centre for Extragalactic Astronomy, Physics Department, Durham University, South Road, Durham DH1 3LE, United Kingdom\\
$^{7}$Leiden Observatory, Leiden University, PO Box 9513, 2300 RA Leiden, the Netherlands\\
$^{8}$School of Physics, H.H. Wills Physics Laboratory, Tyndall Avenue, University of Bristol, Bristol BS8 1TL, United Kingdom\\
$^{9}$Centre for Astrophysics Research, School of Physics, Astronomy and Mathematics, University of Hertfordshire, College Lane, Hatfield AL10 9AB, United Kingdom\\
$^{10}$Astrophysics, Denys Wilkinson Building, Department of Physics, University of Oxford, Keble Road, Oxford OX1 3RH, United Kingdom\\
$^{11}$Department of Physics and Astronomy, Universiteit Gent, Proeftuinstraat 86 N3, B-9000 Ghent, Belgium\\
$^{12}$Centre for Data Science, Artificial Intelligence and Modelling, University of Hull, Cottingham Road, Hull, HU6 7RX, UK\\
$^{13}$E. A. Milne Centre for Astrophysics, University of Hull, Cottingham Road, Hull, HU6 7RX, United Kingdom\\
$^{14}$University of Strasbourg, CNRS UMR 7550, Observatoire astronomique de Strasbourg, 67000, Strasbourg, France\\
$^{15}$SISSA - International School for Advanced Studies, Via Bonomea 265, I-34136, Trieste, Italy\\
$^{16}$IFPU - Institute for Fundamental Physics of the Universe, Via Beirut, 2, 34151, Trieste, Italy\\
$^{17}$Instituto de Astrofísica de Andalucía (CSIC), Glorieta de la Astronomía s/n, 18008, Granada, Spain\\
}

\date{Accepted XXX. Received YYY; in original form ZZZ}

\pubyear{\the\year{}}

\begin{document}
\label{firstpage}
\pagerange{\pageref{firstpage}--\pageref{lastpage}}
\maketitle

\begin{abstract}
%The MeerKAT radio telescope in South Africa is one of the pathfinder instruments of the Square Kilometre Array (SKA). 
%Large 
MeerKAT surveys of the atomic hydrogen (\HI) content of galaxies, such as %Looking At the Distant Universe with the MeerKAT Array (
%LADUMA %) 
%and 
the MeerKAT International GigaHertz Tiered Extragalactic Exploration-\HI\ (MIGHTEE-HI), %) 
are producing samples of hundreds of \HI\ detections, %, enabling studies of the dependence of environment, as well as redshift evolution studies past $z > 0.2$. % MeerKAT is currently the most sensitive radio interferometer for neutral hydrogen (HI) studies with the 21-cm lines. Observations and data reduction for large surveys such as LADUMA and MIGHTEE-HI are well underway, and 
enabling new tests of galaxy evolution models employed in hydrodynamical simulations. %, including the redshift evolution of \HI\ scaling relations and dependencies on environment. % tools for producing mock \HI\ datacubes from simulations allow for more realistic comparisons of \HI\ between these radio observations and the newest galaxy simulations. 
Using published MIGHTEE-HI catalogues, %from early MeerKAT commissioning and the latest COSMOS field release, 
we create mock samples of \HI\ galaxies from the \simba\ and \simbac\ high-resolution and 100~$h^{-1}$Mpc boxes, and the COLIBRE L200m6 simulation box, and construct mock spectral-line 21-cm data cubes with the Mock Observation Cubes of \HI\ ({\sc mochi}) tool. %Through the Source Finding Algorithm ({\sc SoFiA}) software, 
We investigate the differences between samples selected only on observed \HI\ mass, versus selection including stellar mass (\ms) information. 
When using stellar mass information in sample selection, we find that COLIBRE, with larger box sizes and higher mass resolution, is better able to replicate a representative sample, although \simba\ and \simbac\ fare better at reproducing the highest \fhi\ (\mhi/\ms) sources (log$_{\rm 10}$($f_{\rm HI}$)~$> 1$). The M$_{\rm HI}$-only selection method deviates more from MIGHTEE measures of $M_{\rm HI}$ or star formation rate at the high-$M_{*}$ end. 
Accurate \mhi\ values are recovered from the majority of mock \HI\ cubes that have typical MIGHTEE-HI noise included. 
When considering inclination-corrected W50 spectral-line widths, generally good agreement is found between the mock cubes and observed MIGHTEE measurements; mock cubes from \simba\ and COLIBRE have a slightly smaller median W50, while \simbac\ mock cubes have slightly higher median W50 measurements.%, although higher SNR {\sc SoFiA} detections have thinner spectra. 
\end{abstract}

\begin{keywords}
ISM: general -- radio lines: galaxies -- galaxies: general 
\end{keywords}

%%%%%%%%%%%%%%%%%%%%%%%%%%%%%%%%%%%%%%%%%%%%%%%%%%

%%%%%%%%%%%%%%%%% BODY OF PAPER %%%%%%%%%%%%%%%%%%

\section{Introduction}

Atomic hydrogen (\HI) gas within galaxies is the reservoir from which molecular hydrogen, and subsequently star formation, arises. The distribution of \HI\ can extend well beyond the stellar disc of galaxies, and hence can trace environmental processes shaping galaxy evolution such as tidal interactions and ram-pressure stripping \cite[e.g.][]{Broeils1997, Oosterloo2005, Leroy2008, Serra2013, Saponara2018}. %Studies of \HI\ also informed on the presence of dark matter halos in which galaxies are embedded in (CITATIONS).  
The 21-cm `spin-flip' transition of \HI, visible to radio telescopes, has been an effective method for detecting \HI\ within and beyond the local Universe. Previous large-area (untargeted) \HI\ emission surveys include the \HI\ Parkes All Sky Survey \citep[HIPASS;][]{Meyer2004} and the Arecibo Legacy Fast ALFA Survey \citep[ALFALFA;][]{Haynes2018}, respectively amassing 5,000+ and 30,000+ unresolved \HI\ detections, toward galaxies with stellar masses down to $M_{*} \approx 10^{7}~$M$_{\odot}$ \citep{Durbala2020}. The extended GALEX Arecibo SDSS Survey \citep[xGASS;][]{Catinella2018} is another project that collected \HI\ detections and upper limits for a targeted sample of galaxies with stellar masses down to $M_{*} = 10^{9}~$M$_{\odot}$. However, large samples of less massive galaxies remain understudied in \HI. 

More recent radio telescopes have improved \HI\ samples in spatial resolution, redshift coverage, and sensitivity, revealing systems that are lower in \HI\ mass (\mhi) to larger distances. The Five-hundred-metre Aperture Spherical Telescope \cite[FAST;][]{Nan2011,Jiang2020} has a few large-area \HI\ emission surveys: the FAST all Sky \HI\ survey \cite[FASHI;][]{Zhang2024}, the Commensal Radio Astronomy Fast Survey \citep[CRAFTS;][]{Li2018}, and the FAST Hundred-deg$^{2}$ \HI\ Deep Survey \citep[HD$^{2}$;][]{Xu2026}. The APERture Tile In Focus \cite[Apertif;][]{Cappellen2022} system, using an upgrade of the Westerbork Synthesis Radio Telescope, has covered approximately one thousand square degrees of sky \citep{Adams2022}, and also probed dwarf galaxies with stellar masses $M_{*} \approx 10^{8}~$M$_{\odot}$ \citep{Siljeg2025}. The Australian Square Kilometre Array Pathfinder telescope \cite[ASKAP;][]{Hotan2021} features the Widefield ASKAP L-band Legacy All-sky Blind surveY \cite[WALLABY;][]{Koribalski2020}, which has released two Pilot Survey datasets to date \citep{Westmeier2022,Murugeshan2024}. 

%A leading SKA precursor is MeerKAT . 
MeerKAT \citep{Jonas2016} has a superior combination of sensitivity and spatial resolution %that %is better suited to detect lower mass (\mhi\ $<~10^{9}$~M$_{\odot}$) galaxies in \HI\ than previous studies. 
for \HI\ detections than previous studies, enabling a new \HI\ population census.
The MeerKAT International GigaHertz Tiered Extragalactic Exploration survey \cite[MIGHTEE;][]{Jarvis2017} includes an \HI\ emission component \cite[MIGHTEE-HI;][]{Maddox2021,Heywood2024}. In addition, the Looking At the Distant Universe with the MeerKAT Array \citep[LADUMA;][]{Blyth2016} survey is to be the deepest \HI\ emission study by targeting a single field. Both MIGHTEE-HI and LADUMA have observed their respective fields for $\sim$1,000 hours to date, with data reduction and analysis ongoing \citep[e.g.][Munira et al., submitted]{Kazemi-Moridani2025,Glowacki2026b,Ponomareva2026,Tudorache2026}.  Using the data reduction method reported by \citet{Heywood2024} of MIGHTEE-HI observations of the Cosmic Evolution Survey (COSMOS) field, \citet{Jarvis2025} reported 11 detections at $z > 0.25$ from MIGHTEE-HI observations, and \citet{Maksymowicz-Maciata2026} reported almost 300 \HI\ detections at $z < 0.1$, with several hundred more expected from the XMM Large-Scale Structure (XMM-LSS) field observations recently reduced. An advantage of these relatively smaller-field but deeper \HI\ surveys is the availability of ancillary information, allowing for stellar masses and star formation rate (SFR) measures to be readily computed, and redshift information to confirm \HI\ detections. The Deep Investigation of Neutral Gas Origins survey \citep[DINGO;][]{Rhee2023} with ASKAP, although less sensitive than LADUMA and MIGHTEE-HI, also probes the Galaxy And Mass Assembly (GAMA) field, which has a wealth of multi-wavelength data available. Such information is not currently available for many larger area or all-sky surveys, at least until future facilities enter full operations in the coming years such as the 4-metre Multi-Object Spectroscopic Telescope \citep[4MOST;][]{deJong2012}. Recently DR1 of the Dark Energy Spectroscopic Instrument \citep[DESI;][]{DESICollaboration2026} has improved this situation.

These rapidly growing deep, high-resolution \HI\ survey samples offer an opportunity to more stringently 
%not only conduct new observational studies of e.g. the environmental dependence on \HI\ distributions or the redshift evolution of \HI\ scaling relations such as the radial acceleration relation \citep[RAR;][V{\u{a}}r{\u{a}}{\textcommabelow s}teanu et al., in prep.]{Varasteanu2025}, but to 
test hydrodynamical galaxy formation simulations, some of which meet expectations of the \HI\ distribution in and around simulated galaxies, albeit generally not directly predicting the \HI\ content. \citet{Dave2013} and \citet{Vogelsberger2014} conducted early comparisons of their simulations to \HI\ mass functions from ALFALFA, finding reasonable agreement.  \citet{Bahe2016} and \citet{Crain2017} examined the neutral hydrogen content of galaxies within the Evolution and Assembly of GaLaxies and their Environments \citep[EAGLE;][]{Schaye2015} simulation suite, with broad agreement with observations albeit \citet{Bahe2016} noted they found up to 80~per~cent of their galaxies contain spuriously large \HI\ holes, attributed to EAGLE feedback implementations. 
The \HI\ properties from IllustrisTNG \citep[TNG, The Next Generation;][]{Pillepich2018} was examined through works by e.g. \citet{Diemer2019}, \citet{Stevens2019}, and \citet{Gebek2023} through separate post-processing frameworks; it should be noted that differences in these post-processing prescriptions can explain differences between findings from TNG and observations. 
Examples of studies with smaller sample sizes at higher resolution, meanwhile, include \citet{Marinacci2017}, who examined the \HI\ content of 30 Milky Way-sized haloes from the Auriga simulations \citep{Grand2017}, which were more gas-rich than nearby systems in observations, and \citet{Gensior2023}, who considered 22 non-interacting Milky Way-mass galaxies from the FIREbox cosmological volume \citep{Feldmann2023}. The Tully-Fisher relation (TFR) has also been examined, such as for the baryonic TFR with \simba\ simulation galaxies \citep{Glowacki2020,Glowacki2021}, and through TNG galaxies for several photometric band measures of the TFR \citep{Baes2025} through the SKIRT radiative transfer code \citep[][]{Baes2011,Camps2015,Camps2020}.

In a broader analysis, \citet{Dave2020} compared the gas properties of galaxies within \simba\ \citep{Dave2019}, EAGLE and IllustrisTNG simulations to ALFALFA and xGASS results. While the simulations broadly agreed with \HI\ scaling relations at $z = 0$, clear differences were evident such as EAGLE yielding insufficient \HI\ in green valley galaxies, and both IllustrisTNG and \simba\ overproducing cold gas in massive galaxies. These differences highlight the power of gas observations to discriminate between models in simulations that were constrained to match stellar properties. Furthermore, strong qualitative evolutionary differences were predicted, although higher-redshift comparison samples are still being amassed. A key limitation of those works was that they took aggregate \HI\ predictions, with a post-processing step necessary to predict \HI\ fractions in the interstellar medium in each simulation (computed in disparate ways), without accounting for radio telescope observational effects
%How each simulation identified galaxies and galaxy halos, and in turn the amount of \HI\ assigned to each sample, also differed from observations which rely on 
within spectral-line data cubes 
%convolved with radio telescope properties 
such as the resolving beam and noise.

Recently, tools have emerged that enable a more `apples-to-apples' comparison between simulations and \HI-21cm data. The Mock Array Radio Telescope Interferometry of the Neutral ISM \citep[{\sc martini};][]{Oman2024} tool enables the creation of mock \HI\ spectral-line data cubes from galaxy simulations\footnote{\url{https://github.com/kyleaoman/martini}}. The Mock Observation Cubes of \HI\ tool \citep[{\sc mochi};][]{Perron-Cormier2025} is an alternative\footnote{\url{https://github.com/mathieu-pc/mochi/}}. These tools have enabled more direct studies producing predictions for current and upcoming surveys, such as the LADUMA study of the potential redshift evolution of the baryonic Tully-Fisher relation \citep{Glowacki2021}, and \HI\ asymmetry studies for a mock sample of the Apertif Medium-Deep \HI\ imaging survey \citep{Hank2025}. In the work by \citet{Perron-Cormier2025}, a mock sample of WALLABY Pilot Survey detections was made by selecting \simba\ galaxies with observed \HI\ masses matching those found observationally, creating mock cubes, and analysing the 1D to 3D \HI\ asymmetries in both WALLABY observations, and corresponding \simba\ mock data cubes. (Another approach is to directly replicate a survey's selection through e.g. direct source finding within the simulation itself or applying flux limits to forward modelling; see e.g. \citet{Brooks2017,Dutton2019,Oman2024b,Oman2026}.)

A similar sample mocking approach can be applied to other survey samples, in particular the MeerKAT surveys
%Mock samples which involve data cubes akin to observed cubes will better enable direct comparisons for current and upcoming MeerKAT studies. 
MIGHTEE-HI and LADUMA.  In these surveys, \HI\ detections are supported by ancillary multi-wavelength data enabling stellar mass measures from spectral energy distribution (SED) fitting, as opposed to more simplistic photometric conversions used for most WALLABY detections to date. This enables an investigation on selecting a population of simulated galaxies that most resemble the ones detected by surveys such as MIGHTEE-HI. This in turn can allow for more in-depth comparisons of e.g. scaling relations to be tested between observations and simulations. Moreover, it offers more options for sample selection. While one can select a mock sample based on \mhi\ alone, as done by \citet{Perron-Cormier2025}, it is possible within LADUMA and MIGHTEE-HI to 
%(these surveys search for any and all \HI\ within the searched fields rather than conducting targeted observations of galaxies with known stellar masses), would 
 select on additional quantities such as stellar mass, which enables an alternate comparison with samples selected only on \mhi\ which can significantly vary in e.g. stellar mass (\ms).  By comparing such samples we can ask more in-depth questions, namely: (i) does selecting simulated galaxies that more closely resemble these observed samples in multiple properties significantly alter the sample distribution and hence potential results?; (ii) how well do mock cubes from simulations match measurements from observations in basic properties such as \mhi?; (iii) is the \HI\ gas within galaxies in simulations distributed in the same way as in observed galaxies?

In this work, we investigate the first two questions, and establish the methodology and initial samples for future investigations into (iii), by constructing and analysing the first MockKATs (Mock MeerKAT) samples, using MIGHTEE-HI as a basis with the \simba\, \simbac, and COLd Ism and Better REsolution (COLIBRE) simulations. In Section~\ref{sec:methods} we describe the observational sample, and hydrodynamical simulations used. In Section~\ref{sec:sampleselection} we describe two selection sample methods examined, and compare property distributions between the two. In Section~\ref{sec:sampleselection} we describe the mock data cubes created from these mock samples and examine \HI\ properties compared with the input MIGHTEE-HI sample in Section~\ref{sec:mockcubes}. We summarise our findings in Section~\ref{sec:conclusions}.

\section{Methods}\label{sec:methods}

%We first describe the observational sample we aim to mock.

\subsection{Observational sample}\label{sec:mightee}

\begin{table*}
\addtolength{\tabcolsep}{-0.2em}
\begin{tabular}{llllll}
\hline
MIGHTEE-HI sample \\
Sample & Number of galaxies & Available properties used \\
\hline
DR1 & 175 & \mhi, \ms, SFR, $W50$ \\ %\citep{Maksymowicz-Maciata2026} \\
Early Science catalogue & 210 & \mhi, \ms \\% \citep{Maddox2021}\\
Combined & 337 & See above\\
\hline
\hline
Simulations used \\
Name & Box sizes & Redshifts of snapshots & $m_{\rm gas~res}$ & $m_{\rm DM~res}$ & $M_{*,min}$ \\
 & & & M$_{\odot}$ & M$_{\odot}$ & M$_{\odot}$ \\
\hline
\simba\ & 100, 25~$h^{-1}$\,Mpc & 0, 0.017, 0.034, 0.051, 0.068, 0.085, 0.102 & 1.82$\times$10$^{7}$ & 9.6$\times$10$^{7}$ &  5.8$\times10^{8}$, 8.3$\times10^{7}$ \\ 
\simbac\ & 100, 25~$h^{-1}$\,Mpc & 0, 0.017, 0.034, 0.051, 0.068, 0.085, 0.102 & 1.82$\times$10$^{7}$ & 9.6$\times$10$^{7}$ &  5.8$\times10^{8}$, 8.3$\times10^{7}$ \\ 
COLIBRE & 200~cMpc & 0 & 1.8$\times$10$^{6}$ & 2.4$\times$10$^{6}$ &  1$\times10^{6}$  \\ %0.434 pm 0.002
\hline
\hline
\end{tabular}
\caption{Summary of the observed MIGHTEE-HI galaxies we use for constructing mock samples of, and the properties of the simulations used in this work.}
\label{tab:info}
\end{table*}

The MIGHTEE survey \citep{Jarvis2017} collects radio continuum, spectral line, and polarisation commensally. $\sim$1000~hours of MeerKAT observations for the MIGHTEE survey in the L-band (856–1712~MHz) have been taken of four extragalactic deep fields: the COSMOS field, the XMM-Newton Large Scale Structure field (XMM-LSS), the southern region of the European Large Area ISO Survey (ELAIS-S1), and the extended Chandra Deep Field South (CDFS). The centre of the CDFS has separate deep observations also numbering $\sim$1000~hours, focused on spectral-line studies, for the LADUMA survey.

A preliminary set of MIGHTEE data products comes from MeerKAT Early Science observations at a relatively coarse spectral resolution (only 4,096 channels across the whole L-band, or a spectral resolution of 208.8~kHz, corresponding to $\nu = 44$~km\,s$^{-1}$ at $z = 0$). These observations featured a single pointing of the COSMOS field (16 hours on-source), and three pointings in the XMM-LSS field (each with 12 hours on-source). We consider the catalogue of  276~galaxies detected in \HI\ produced from these MIGHTEE Early Science observations \citep{Maddox2021}. 

In addition, \citet{Heywood2024} describe the data reduction method for the MIGHTEE DR1 release, focused on the COSMOS field, consisting of a close-packed mosaic of 15 pointings, resulting in 94.2~hr effective integration time at 26~kHz spectral resolution (5.5~km\,s$^{-1}$ at $z = 0$). \citet{Maksymowicz-Maciata2026} presented this DR1 source catalogue of 293 \HI\ detections at $0.004 < z < 0.093$, with the early science catalogue finding detections of \HI\ up to $z = 0.084$. We cross-match between the DR1 and Early Science catalogues and for sources common to both, we take the DR1 measured properties where available. Next, we remove sources from the DR1 catalogue with a flag indicating that the source is a low-confidence detection, blended or confused (where multiple optical galaxies could not be easily separated across a common \HI\ envelope), has no reliable inclination measurement, or is possibly contaminated by foreground/background sources \citep[see section 4.7 of][]{Maksymowicz-Maciata2026}. As one of our examined sample selection methods from simulations relies on stellar mass information, we also remove sources without reliable \ms\ information available from these catalogues. We are left with 337 MIGHTEE-HI galaxies covering the COSMOS and XMM-LSS fields to construct mock samples of (175 and 210 galaxies from the DR1 and early science catalogues respectively).

Alongside \HI\ masses and spectral-line width information, the MIGHTEE-HI galaxies identified by \cite{Maksymowicz-Maciata2026} also come with stellar mass and star formation rate (SFR) measurements. Photometry for $Y$, $J$, $H$, and $K$ infrared bands,
measured from the UKIRT Infrared Deep Sky Survey \citep[UKIDSS;][]{Lawrence2007}, was used by the Bayesian Analysis of Galaxies for Physical Inference and Parameter Estimation code \citep[{\sc bagpipes};][]{carnall2018} that uses spectral energy distribution (SED) fitting to obtain \ms\ and SFR estimates. We also use provided stellar mass estimates for the early science MIGHTEE-HI sample \citep{Maddox2021} which have a typical uncertainty of 0.1~dex, derived through the {\sc LePhare} SED fitting code \citep[PHotometric Analysis for Redshift Estimation;][]{Arnouts1999,Ilbert2006} run on HyperSuprimeCam \citep[HSC;][]{Aihara2018,Aihara2019} and near-infrared band photometry from the VISTA Deep Extragalactic Observations (VIDEO) survey \citep{McCracken2012,Jarvis2013}. We do not consider the SFR values derived for sources currently unique to this earlier work due to higher uncertainties. Future larger MIGHTEE-HI samples, including higher 21-cm spectral resolution detections in the XMM-LSS field, will be accompanied with further {\sc bagpipes}-derived estimates of \ms\ and SFR to use for further mock sample selection.

\subsection{Simulations}\label{sec:sims}

We next discuss the simulation suites we use for this first demonstration of MockKATS, which is focused on a few simulations that compute \HI\ fractions on-the-fly rather than through post-processing.

\subsubsection{\simba\ and \simbac}\label{sec:simbac}

\simba\ is a hydrodynamical suite of galaxy simulations \citep{Dave2019} that build on previous MUFASA simulations through improved black hole growth and feedback mechanisms. Like other simulation suites such as EAGLE and TNG which were released at a similar time, \simba\ has been used in numerous comparison studies \citep[e.g.][]{Dave2020}. The \simbac\ simulations \citep{Hough2023}, meanwhile, are a newer version of \simba. \simbac\ features a new chemical enrichment model, where 34 elements are tracked in place of using instantaneous recycling approximations \citep[see][]{Kobayashi2020a,Kobayashi2020b}. In addition, \simbac\ has a new stellar feedback model, weakened with respect to those implemented in \simba\ \citep[see discussion in section 2 of][]{Dave2019}, which was found to have inefficient metal cooling rates and in turn stellar feedback that overheated gas, reducing the number of stars produced. Both \simba\ and \simbac\ use the hydrodynamics and gravity solver {\sc gizmo} \citep{Springel2005, Hopkins2015, Hopkins2017}, and radiation cooling and photoionisation heating of the gas through the {\sc grackle}-3.1 library \citep{Smith2017}. Black holes are seeded and grown during both simulation (albeit seeding is done earlier in \simbac), with a two-mode accretion system implemented: a torque-limited accretion model \citep{Angles-Alcazar2017}, and Bondi accretion from hot gas. In \simba\ and \simbac\ a pressurised equation of state on the ISM is implemented at $n_{\rm H}~>~0.2$~cm$^{-3}$ that follows the relation $T~n^{1/3}$, following \citet{Schaye2008}; see \citet{Dave2016} for details.

In both simulations \HI\ is computed self-consistently within the code, accounting for self-shielding on-the-fly based on the work by \citet[][but molecular cooling is not accounted for since we assume a pressurised equation of state]{Rahmati2013}. The total neutral gas, with the H$_{\rm 2}$ fraction computed using the subgrid prescription of \citet{Krumholz2011} and subtracted to give the \HI\ fraction of gas in \simba\ and \simbac. Galaxies in \simbac\ on average have a slightly higher amount of \mhi\ than \simba\ galaxies, and the expected increase of extended neutral gas in \simbac\ motivates also selecting mock samples from \simbac\ to investigate if mock samples differ to those from \simba. A separate analysis on differences in the \HI\ content and distribution between \simba\ and \simbac\ is underway (Deg et al., in prep.). %We note that the \mhi\ distribution in galaxies for \simbac\ trends to higher masses than the distribution for \simba. 

%In this work, even following cuts to 
The MIGHTEE-HI input sample includes sources with \mhi~$< 5.8\times10^{8}$\,M$_{\odot}$, which is the mass resolution limit of the 100~$h^{-1}$\,Mpc boxes. This box has a initial gas element mass resolution of 1.82$\times$10$^{7}$~M$_{\odot}$, and dark matter particle mass resolution 9.6$\times$10$^{7}$~M$_{\odot}$. Therefore, we use both the  100~$h^{-1}$\,Mpc and higher resolution (by a factor of eight in mass, matching the decrease in volume) 25~$h^{-1}$\,Mpc boxes in both \simba\ and \simbac\ (referred to as `high-resolution', or `high-res' boxes). We use the {\sc caesar} snapshot files, where {\sc caesar} identifies haloes within a simulation snapshot and identifies galaxies using a 6D friends-of-friends (FoF) algorithm\footnote{\url{https://caesar.readthedocs.io/en/latest/}}. Physical properties for both the halo and galaxy are then calculated through {\sc caesar}, which we use for sample selection. We also consider different redshift boxes from \simbac, using the box with the redshift closest to each galaxy's \HI\ redshift in our sample of MIGHTEE-HI detections (up to $z = 0.093$), although we do not expect that using just the $z = 0$ snapshot box for sample selection would cause much difference in our results. %While {\sc caesar} also can compute properties measured through a 30~kpc aperture as opposed to a 6D FoF algorithm, we do not see a significant change in our selection results or corresponding mock cubes with this choice for either simulation. %Unfortunately no larger aperture set of measures is available for {\sc caesar} snapshots of \simbac\ or \simba. %; see Section~\ref{sec:detection} for further discussion of this point. 

\begin{figure*}
\centering{\includegraphics[width=0.49\linewidth]{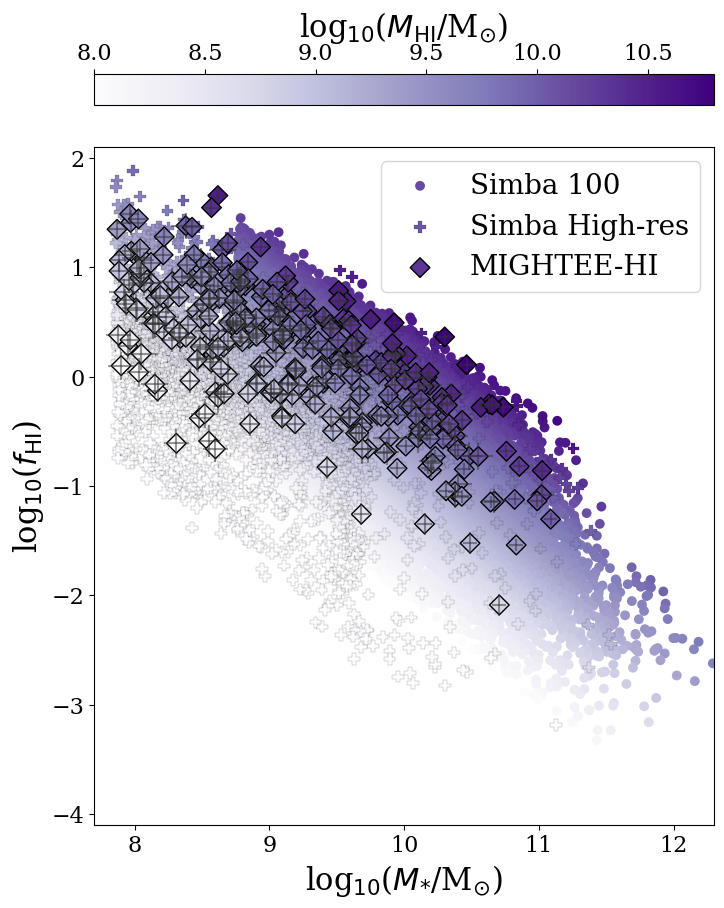}}%
\centering{\includegraphics[width=0.49\linewidth]{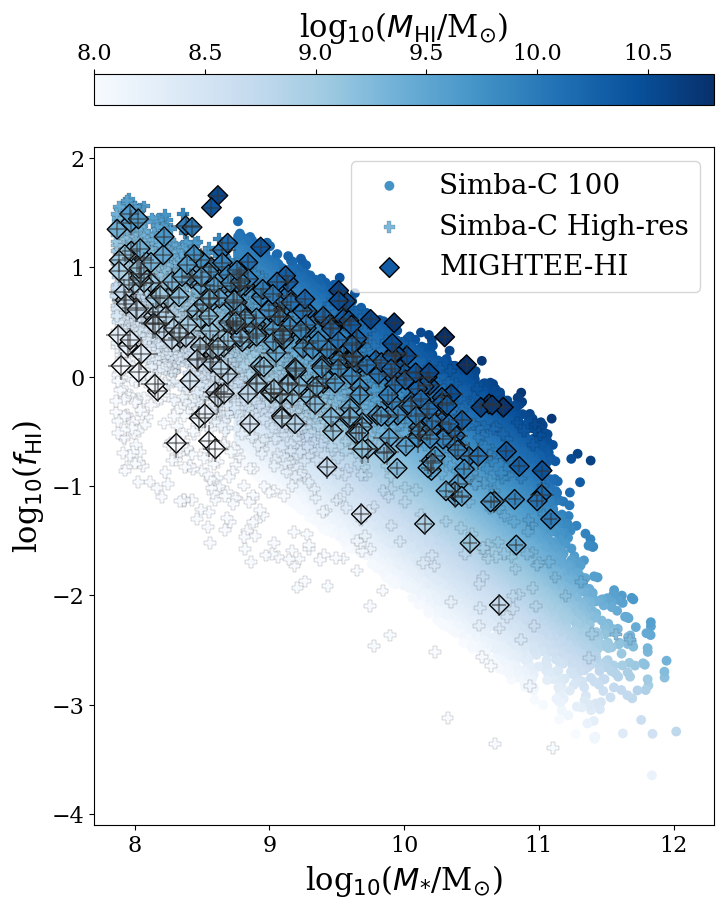}}
\centering{\includegraphics[width=0.49\linewidth]{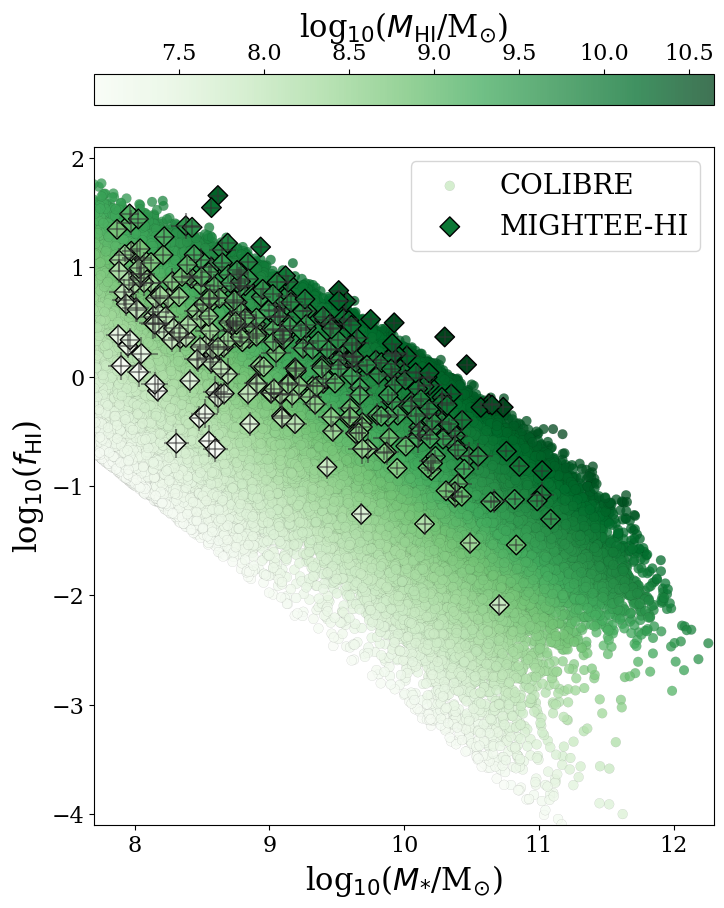}}
\caption{The \fhi\ and \ms\ properties (in log-log space) of \simba\ and \simbac\ galaxies (top row, left and right panels in purple and blue respectively; circles for the 100~$h^{-1}$\,Mpc boxes and plus symbols for the high-resolution 25~$h^{-1}$\,Mpc boxes (log$_{\rm 10}$($M_{\rm HI}$/M$_{\odot}$)~>~8)), and COLIBRE L200m6 galaxies (bottom row; green circles, log$_{\rm 10}$($M_{\rm HI}$/M$_{\odot}$)~>~7). Points are coloured by the $\log_{10}$ \HI\ mass. In each panel we also plot the properties from the MIGHTEE-HI sample of 337 galaxies (larger diamonds with black outlines) and give their uncertainties as grey error bars as provided by \citet{Maddox2021} and \citet{Maksymowicz-Maciata2026}. In some cases error bars fall within the diamond symbols.}
\label{fig:globalcompare}
\end{figure*}

\begin{figure*}
\centering{\includegraphics[width=0.33\linewidth]{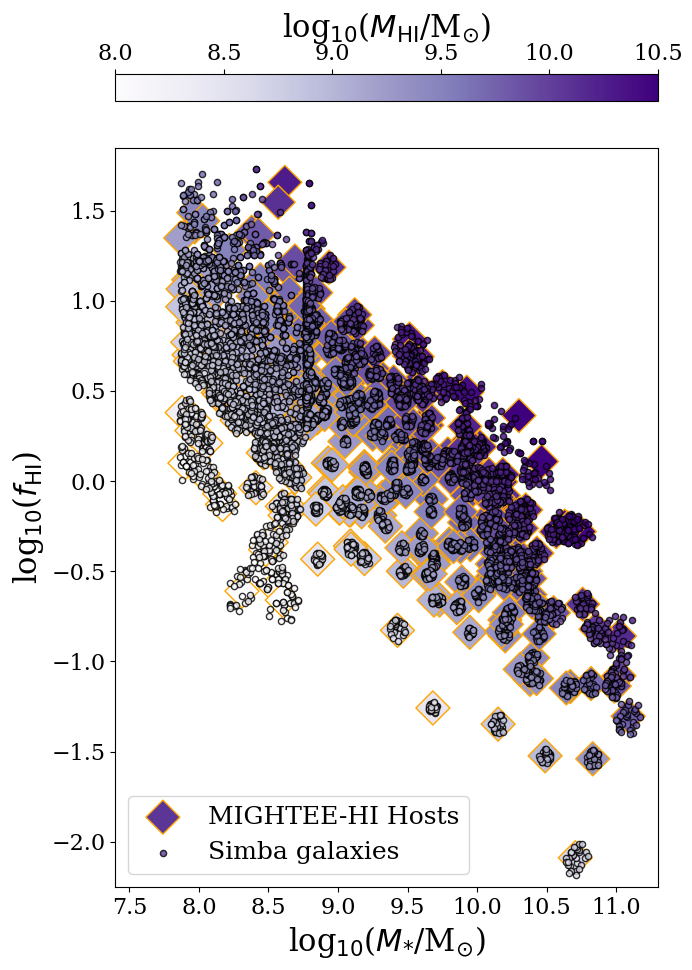}}%
\centering{\includegraphics[width=0.33\linewidth]{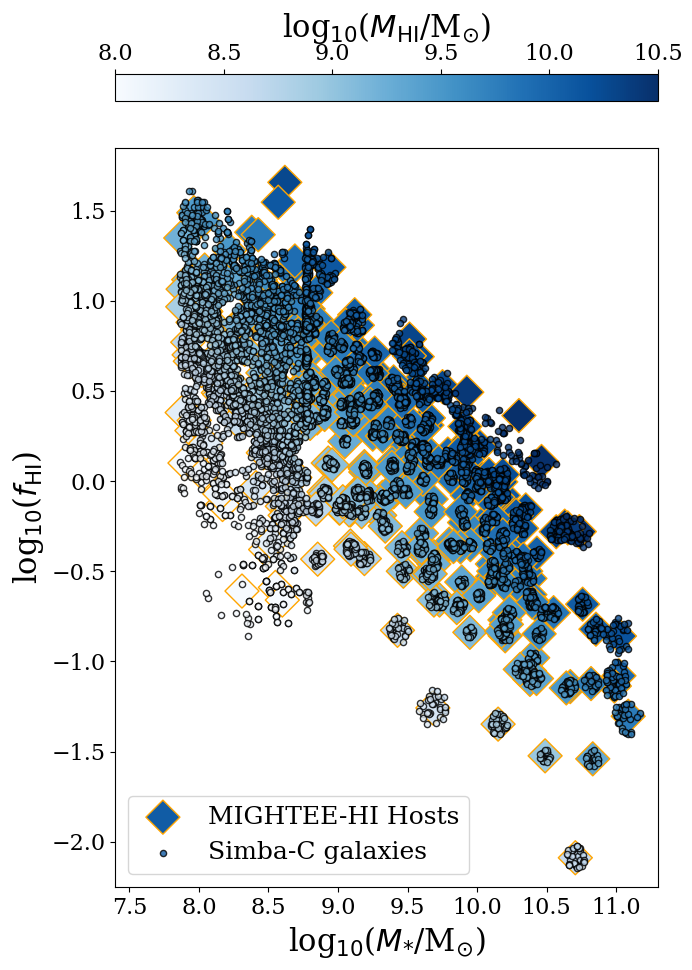}}%
\centering{\includegraphics[width=0.33\linewidth]{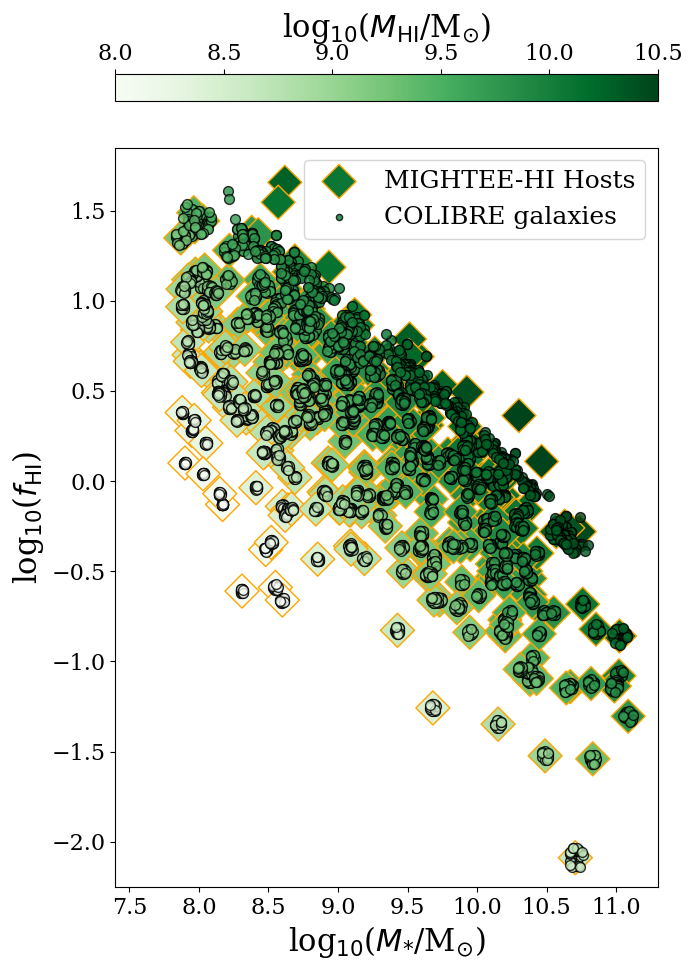}}
\caption{Similar to Figure~\ref{fig:globalcompare}, but only the 30 closest galaxies (circles) in log-log \fhi-\ms\ space to the observed MIGHTEE-HI sample considered here (diamonds) are displayed for \simba\ (left panel, purple), \simbac\ (middle panel, blue), and COLIBRE L200m6 (right panel, green). All points are coloured by log$_{\rm 10}$(\mhi). %- while this correlates with \fhi, this serves as a confirmation of the selection method that the 30 closest in log-log \fhi-\ms\ space will still in most cases also return galaxies with a closely matched \HI\ mass. 
The five closest galaxies in log$_{\rm 10}$(\mhi) for each group of 30 are used for mock samples from both simulations through this selection method to assemble mock Sets 1 -- 5. The few MIGHTEE-HI sources that are not well matched in this 2D parameter space were not removed from the input sample used here for e.g. confusion or low SNR.}
\label{fig:2paramsampleselection}
\end{figure*}

\begin{figure}
\centering{\includegraphics[width=0.99\linewidth]{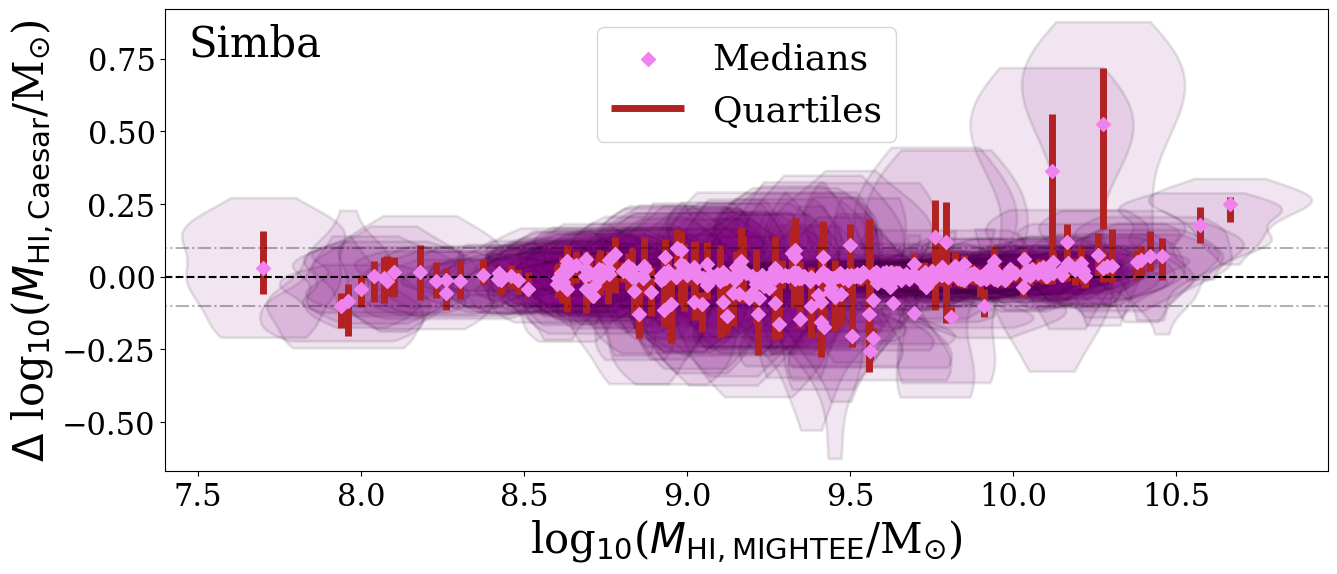}}
\centering{\includegraphics[width=0.99\linewidth]{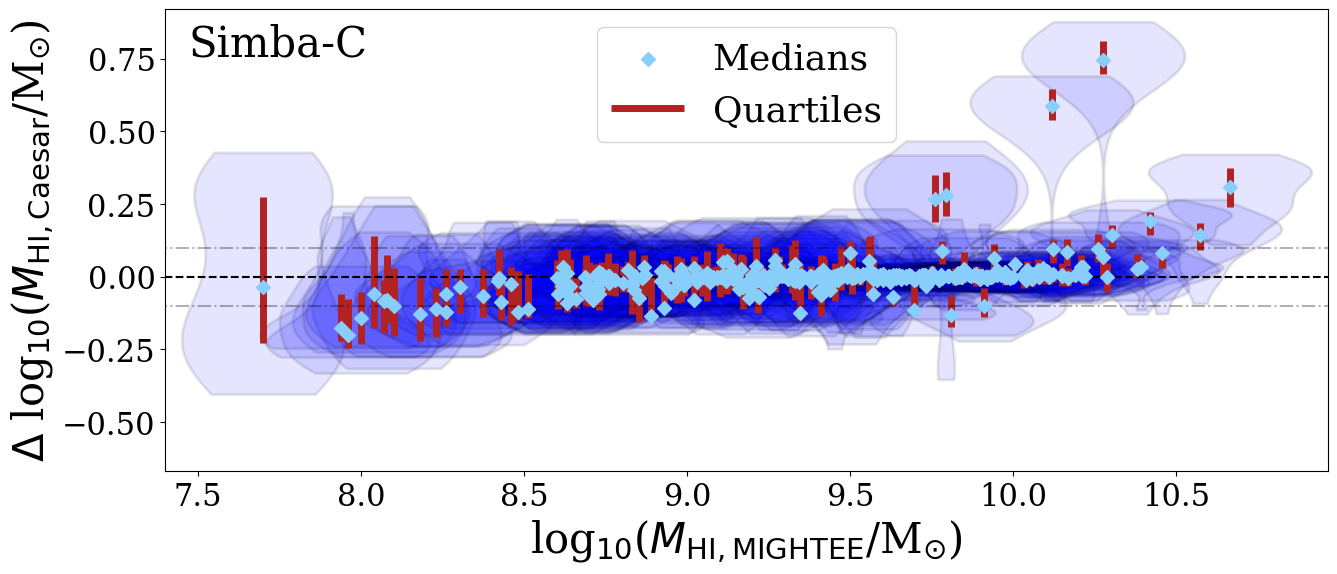}}
\centering{\includegraphics[width=0.99\linewidth]{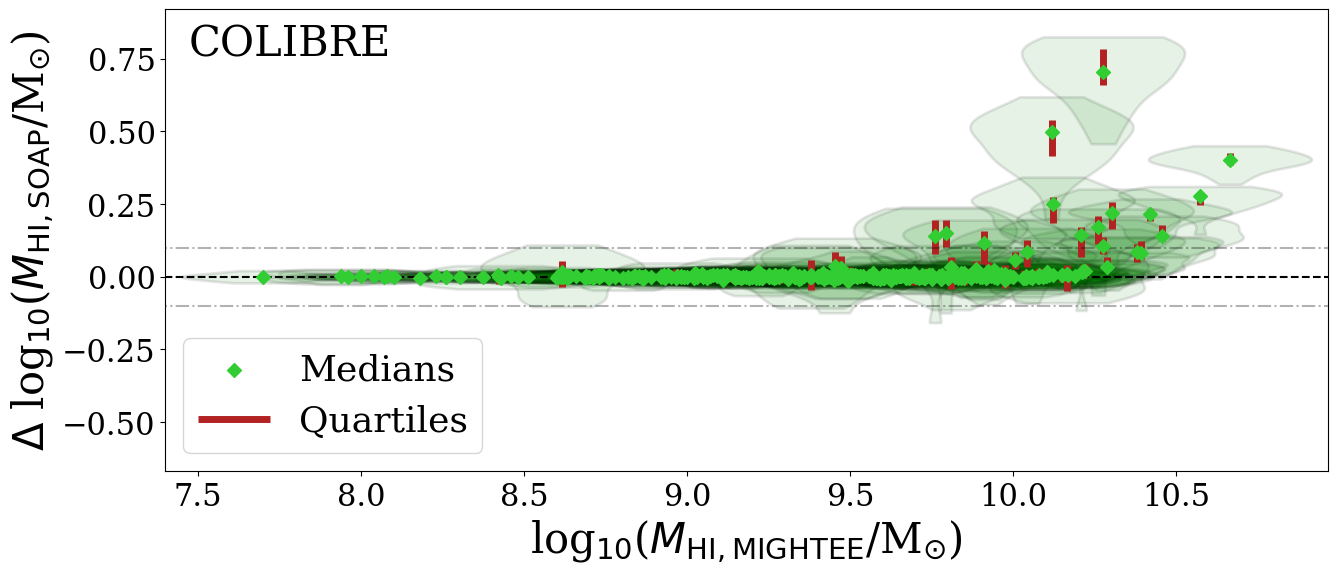}}
\caption{Comparison of $\Delta$log$_{\rm 10}$(\mhi) (log observed MIGHTEE-HI \mhi\ - log simulated galaxy \mhi) against observed MIGHTEE-HI \HI\ mass for each simulation. Shared regions give violin plot distributions for each group of the 30 closest galaxies in 2D log-log \fhi-\ms\ space, circle points are the median of these 30 galaxies, and red bars give the 25 and 75~per~cent quartiles. %Red lines indicate the extent of $\Delta$\mhi\ for the 30 galaxies closest in \fhi-\ms\ parameter space, and green points, coloured by sSFR, the median value of these 30. The left and right panels are for \simbac\ and COLIBRE respectively, and the bottom row is a zoom-in of the top panels using $\Delta$\mhi\ values of $\pm$0.2~M$_{\odot}$. 
The vast majority of matched galaxies have at least five galaxies with $\Delta$log$_{\rm 10}$(\mhi\/M$_{\odot}$) $< 0.1$, or 0.1 dex (grey dashed lines), similar to the observed uncertainty of \mhi\ for these MIGHTEE-HI detections that we made mocks for.}
\label{fig:delMHI}
\end{figure}

\begin{figure*}
\centering{\includegraphics[width=0.33\linewidth]{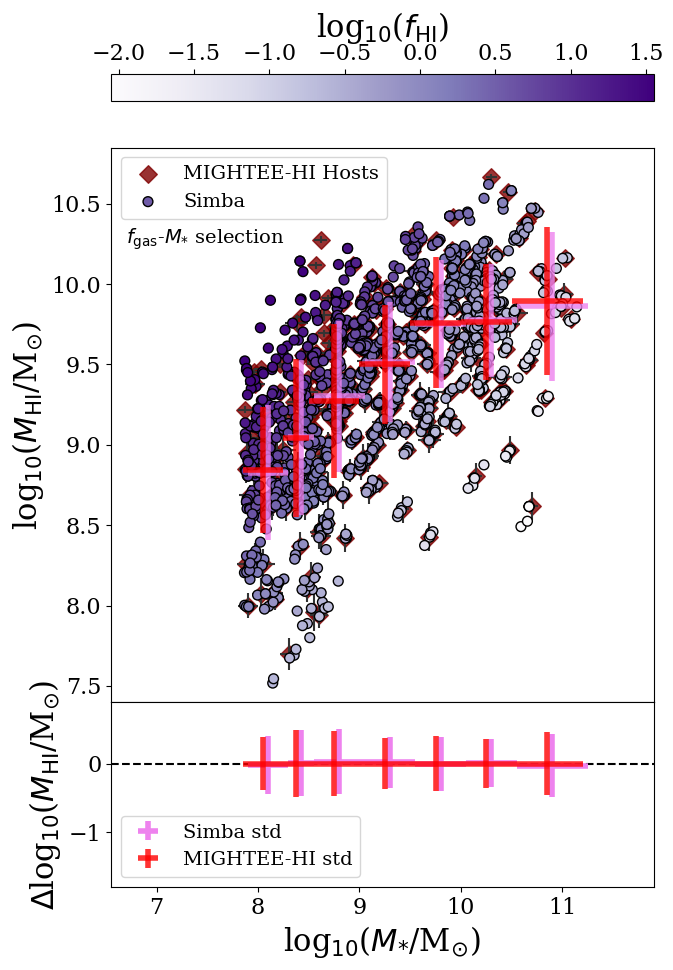}}%
\centering{\includegraphics[width=0.33\linewidth]{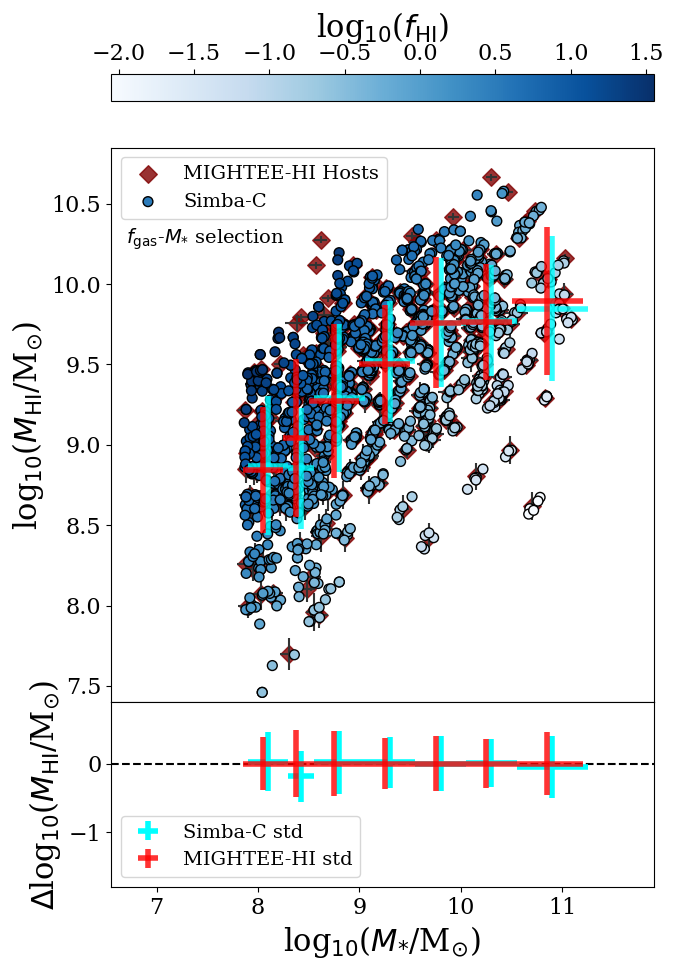}}%
\centering{\includegraphics[width=0.33\linewidth]{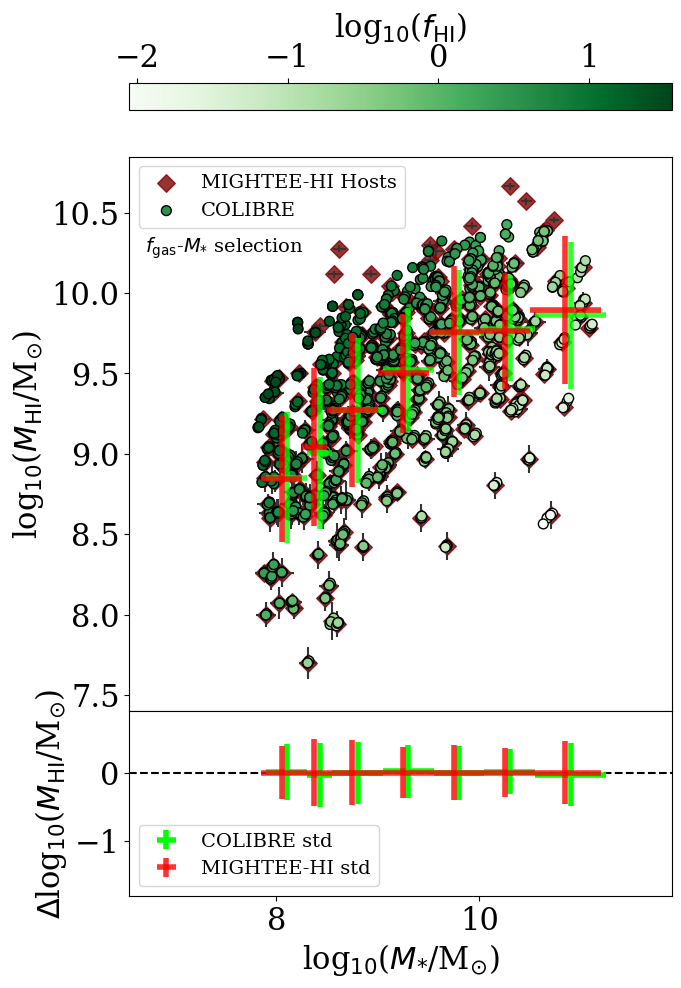}}
\centering{\includegraphics[width=0.33\linewidth]{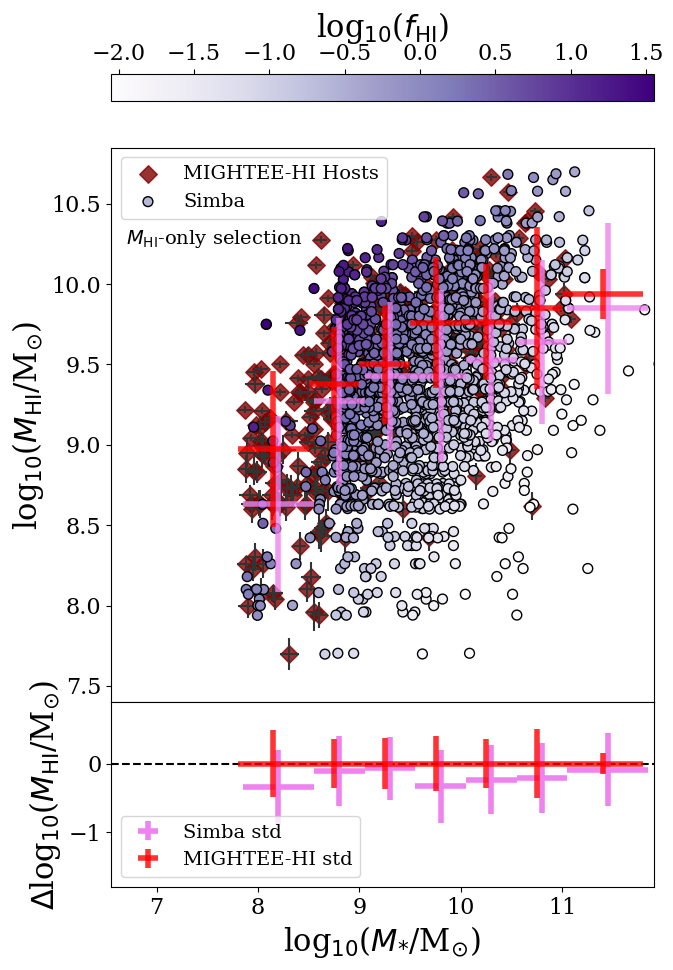}}%
\centering{\includegraphics[width=0.33\linewidth]{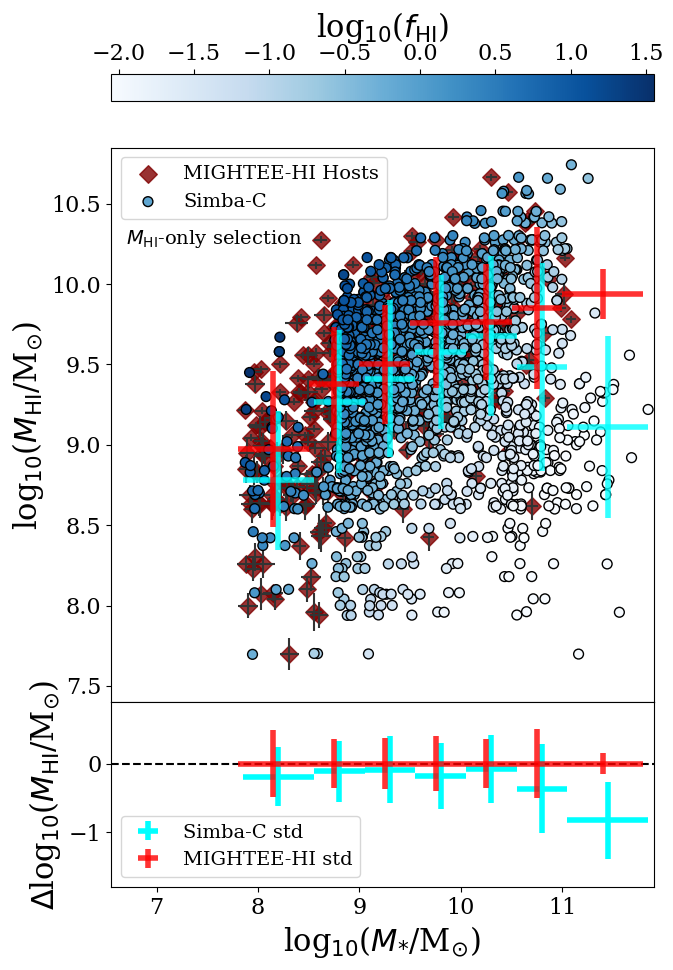}}%
\centering{\includegraphics[width=0.33\linewidth]{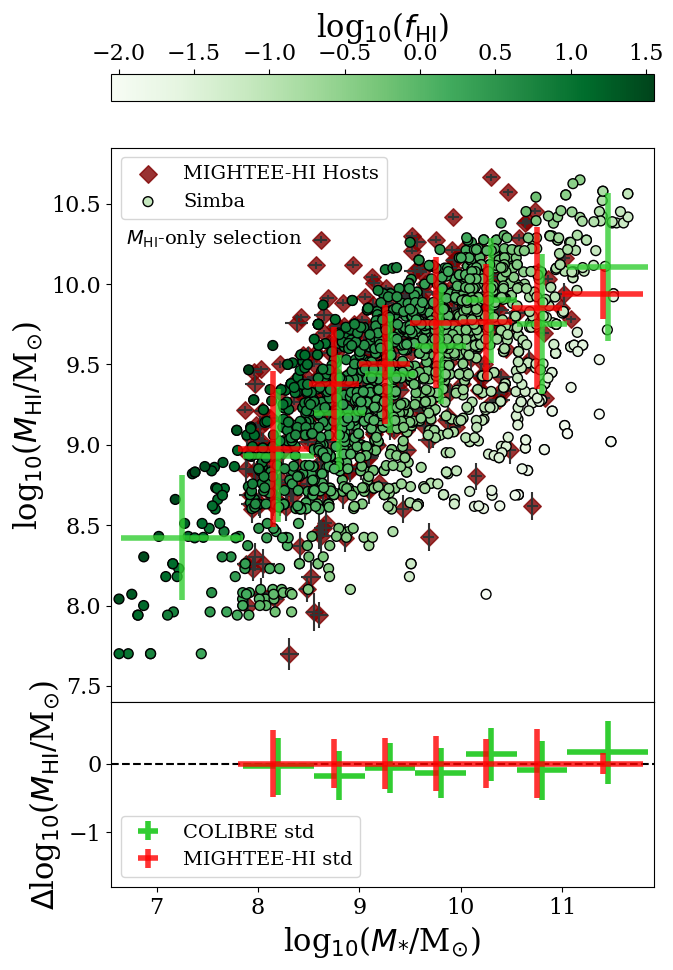}}
\caption{Comparison of measured log \mhi\ and \ms\ properties of the selected \simba\ and \simbac\ galaxies (through {\sc caesar}; left and middle panels in blue and purple points coloured by log \fhi, respectively,) and COLIBRE galaxies (through {\sc soap}; right panels as green points), Sets~1 -- 5. Red diamonds show the MIGHTEE-HI observed measurements, with their uncertainties given as grey error bars. The top row gives the five mock Sets selected by the \fhi-\ms\ selection method, and the bottom row from \mhi\ matching only. The running median for both observations and each simulation is given in a similar colour to their points (always red for MIGHTEE-HI observations), with the standard deviation shown as vertical error bars in each bin. We offset the simulated running median slightly to the right for visibility. In the bottom panel of each row of figures, we give the observed minus the simulated Sets' running medians. Here the log-log \fhi-\ms\ selection method has a tight match between both running medians, while the \mhi-only selection method shows larger deviations, particularly at the high stellar mass end for \simbac.}
\label{fig:comp_mhiVms}
\end{figure*}

\begin{figure*}
\centering{\includegraphics[width=0.33\linewidth]{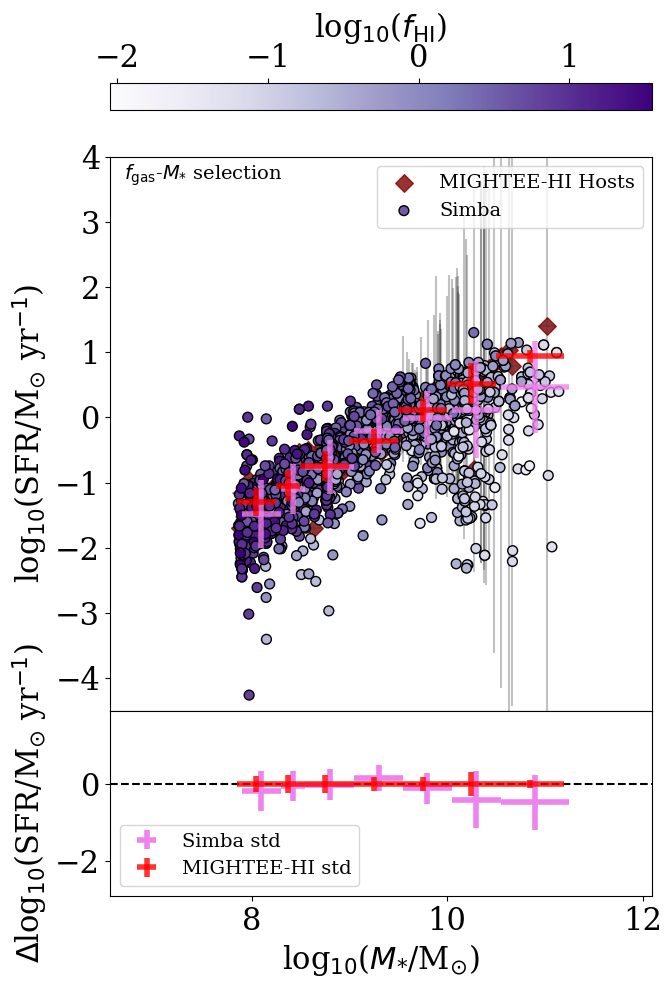}}%
\centering{\includegraphics[width=0.33\linewidth]{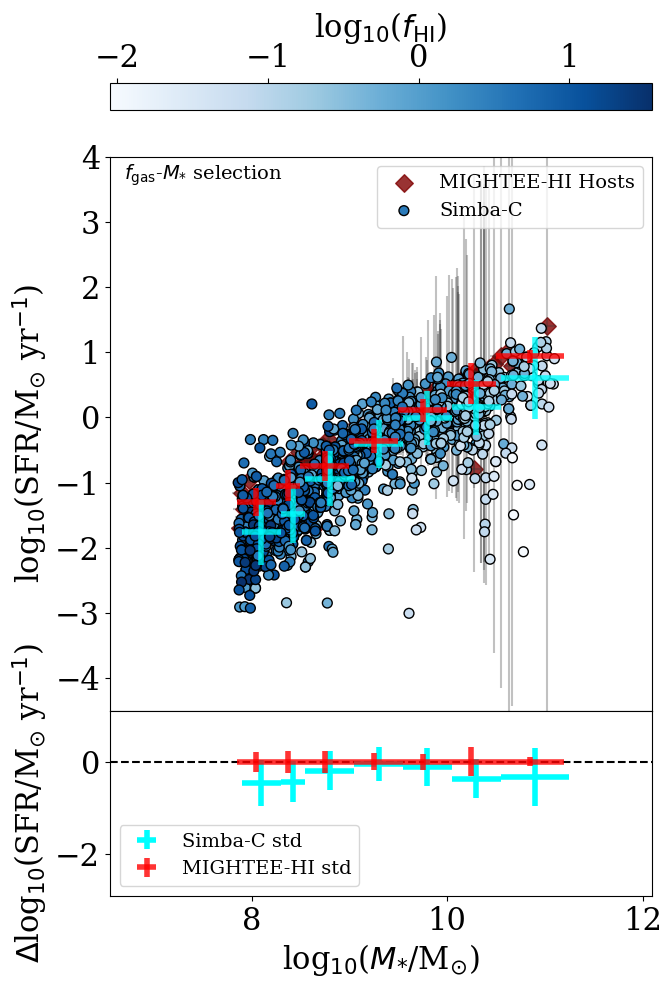}}%
\centering{\includegraphics[width=0.33\linewidth]{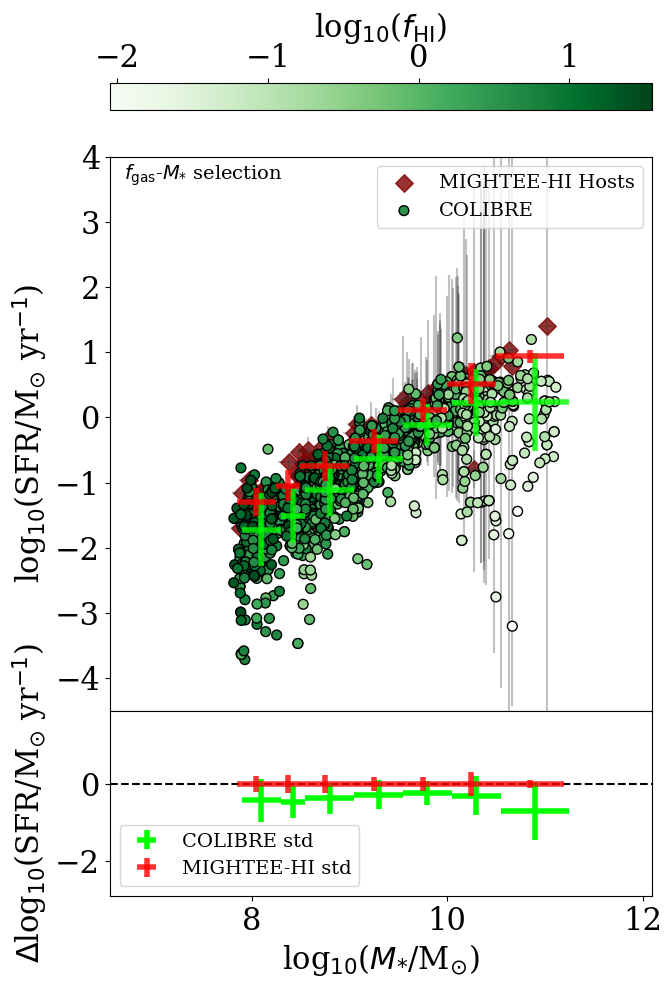}}
\centering{\includegraphics[width=0.33\linewidth]{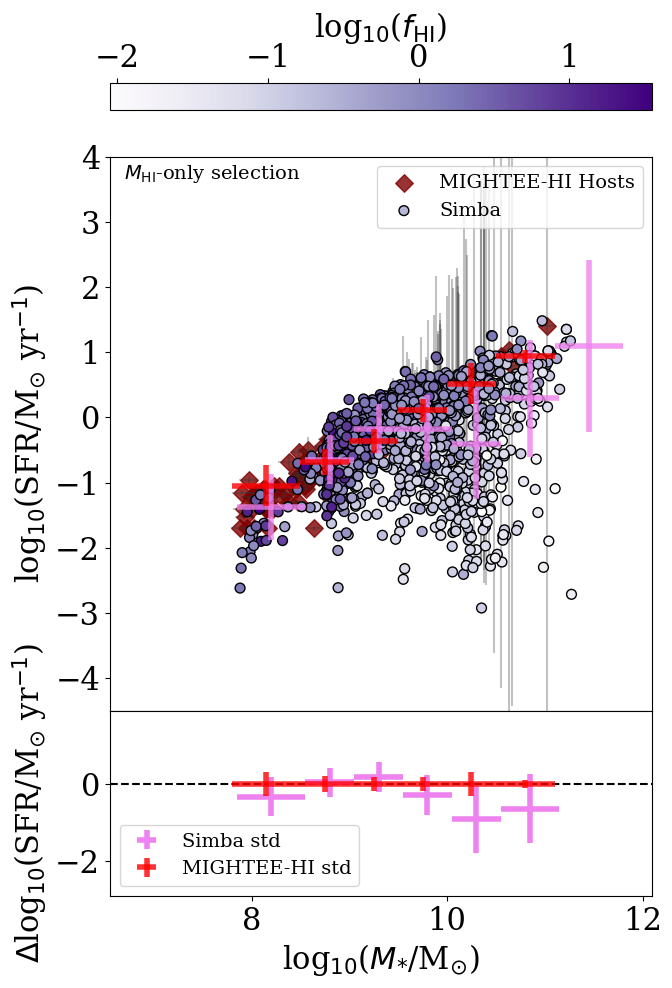}}%
\centering{\includegraphics[width=0.33\linewidth]{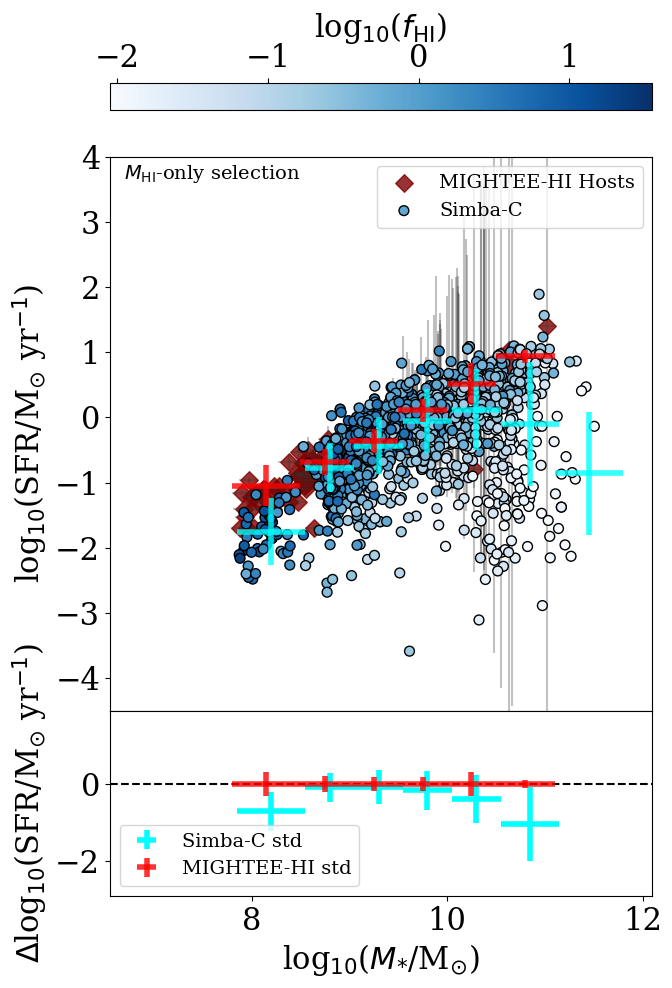}}%
\centering{\includegraphics[width=0.33\linewidth]{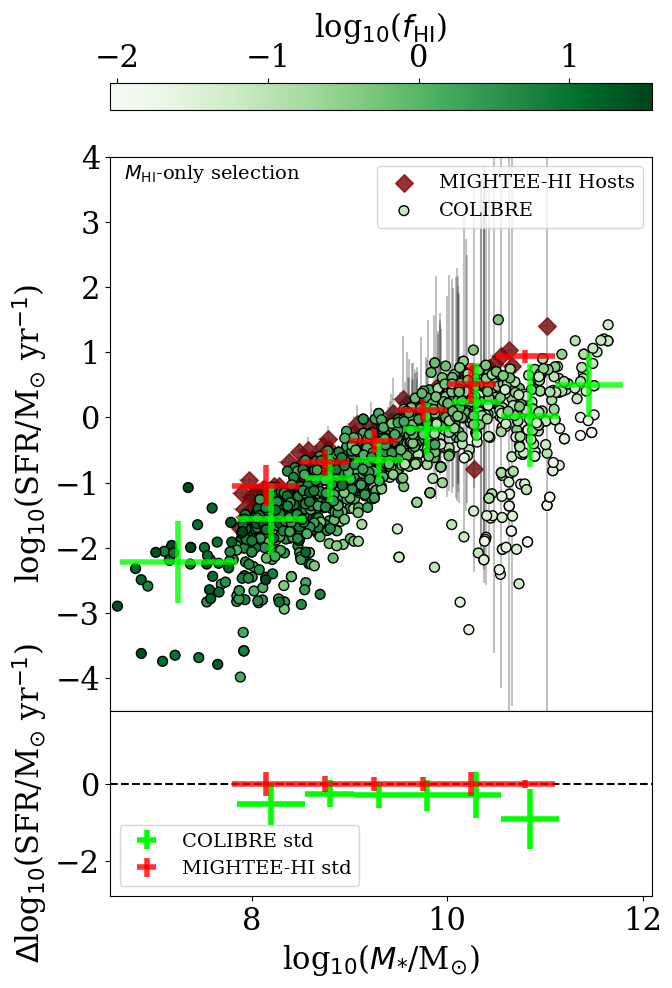}}
\caption{As in Figure~\ref{fig:comp_mhiVms}, but comparing SFR against \ms. We only consider the SFRs for the subset of MIGHTEE-HI galaxies identified by \citet{Maksymowicz-Maciata2026}, which have smaller uncertainties. At both the low- and high-\ms\ ends, lower SFRs are seen for each simulation, also dominated by low \fhi\ galaxies in the high stellar mass regime.}
\label{fig:comp_sfrVms}
\end{figure*}

\begin{figure*}
\centering{\includegraphics[width=0.33\linewidth]{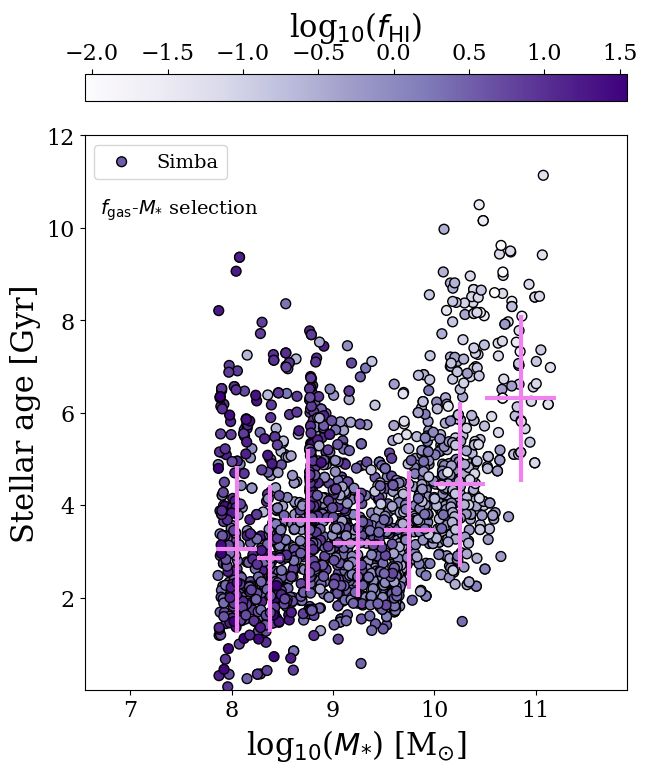}}%
\centering{\includegraphics[width=0.33\linewidth]{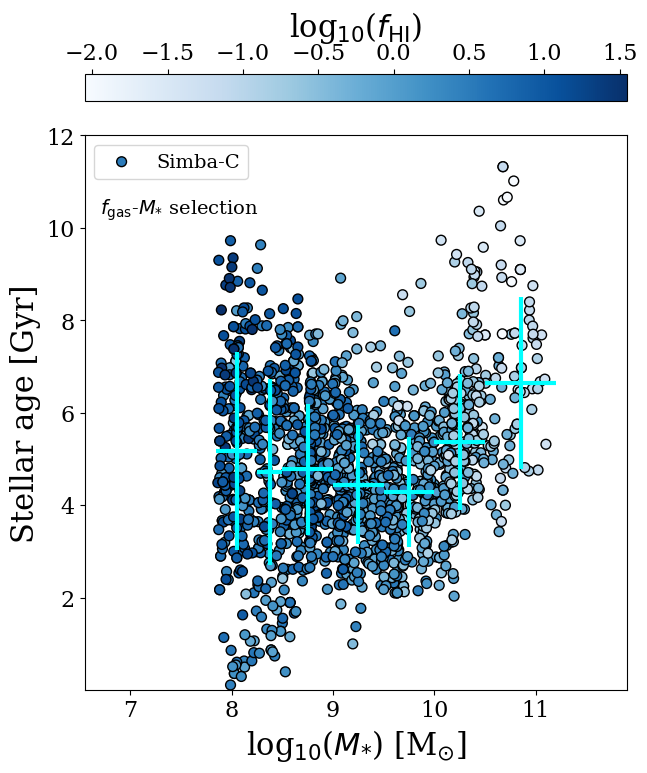}}%
\centering{\includegraphics[width=0.33\linewidth]{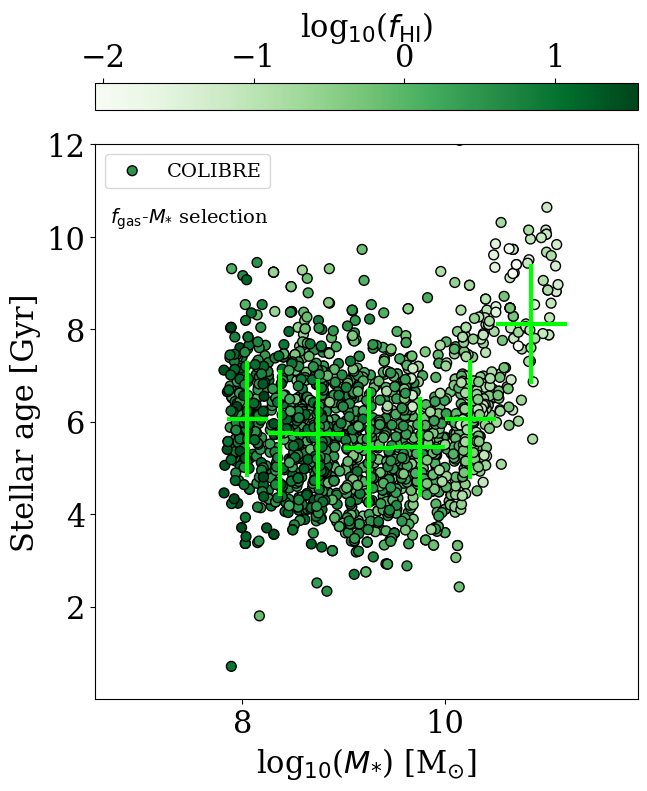}}
\centering{\includegraphics[width=0.33\linewidth]{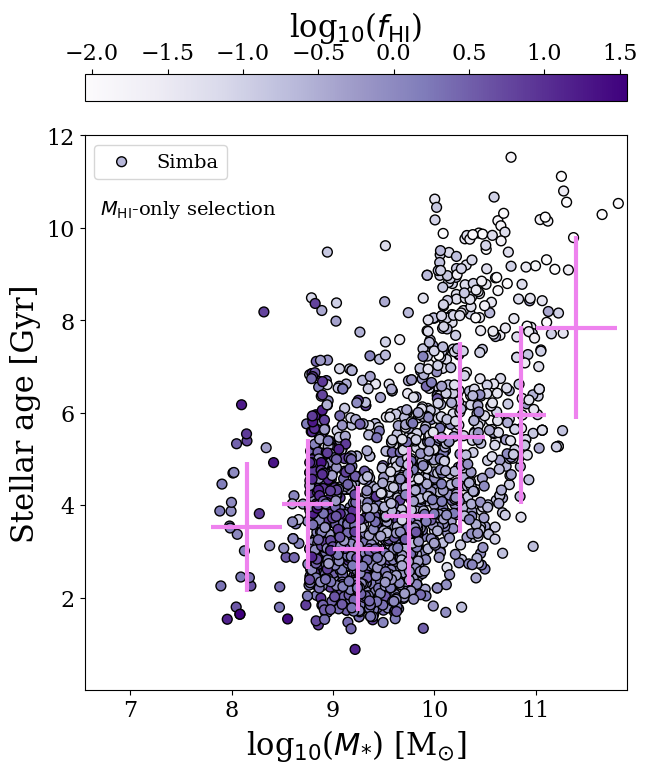}}%
\centering{\includegraphics[width=0.33\linewidth]{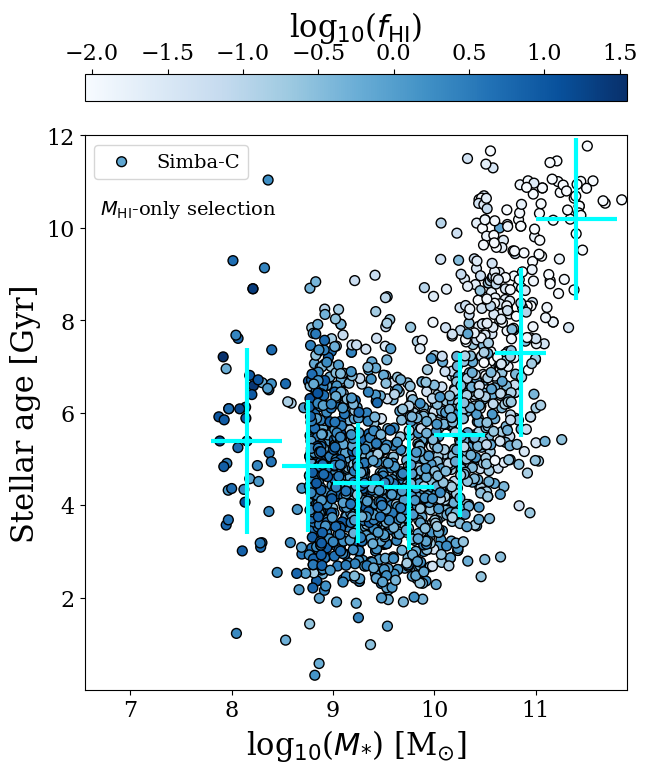}}%
\centering{\includegraphics[width=0.33\linewidth]{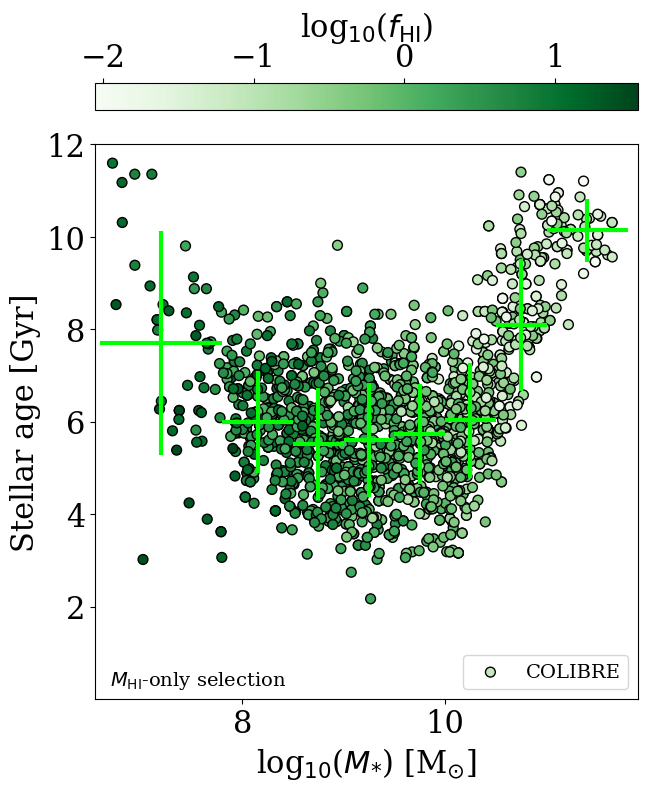}}
\caption{As in Figure~\ref{fig:comp_mhiVms}, but comparing mass-weighted stellar age against \ms, and with no comparison to derived estimates for observed galaxies with MIGHTEE-HI detections, and hence no additional bottom panel.}
\label{fig:comp_ageVms}
\end{figure*}

\subsubsection{COLIBRE}\label{sec:colibre}

The COLIBRE (COLd Ism and Better REsolution) simulations are a new simulation suite \citep{Schaye2026,Chaikin2026} built upon the `SPH (Smoothed Particle Hydrodynamics) With Inter-dependent Fine-grained Tasking' ({\sc swift}) code \citep{Schaller2024}. 
Here {\sc swift} uses the SPHENIX smoothed particle hydrodynamics scheme \citep{Borrow2022}. COLIBRE also incorporates a subgrid model for both chemical enrichment and turbulent diffusion \citep{Correa2026} which allows for the evolution of 12 chemical elements to be tracked. Dust formation, growth, and destruction is computed using the model by \citet{Trayford2026} on the fly, which is coupled to the radiative cooling model \citep{Ploeckinger2025}. Gas in COLIBRE can cool down to $\approx$10~K, far lower than for other large hydrodynamical simulations (typically limited to $\approx$10$^{4}$~K, such as in \simba). This means that the treatment of cold atomic hydrogen is not akin to hotter gas within COLIBRE, and doesn't require post-processing prescriptions to estimate \HI\ fractions of particles. \citet{Schaye2026} demonstrates good agreement for COLIBRE with the observed \mhi-\ms\ relation (see figure 19 of that work). Further in-depth comparisons at $z = 0$ by \citet{Oman2026} further highlight good agreements for the \HI\ mass function and mass-size relation, as well as the baryonic Tully-Fisher relation, with only `some mismatches at the extremes of the galaxy population', making COLIBRE a suitable for investigations based on mock spectral-line cubes.

Various feedback models are also implemented: stellar feedback from e.g. stellar winds and radiation pressure \citep{Benitez-Llambay2026} and from supernova \citep{DallaVecchia2012, Chaikin2023}, and AGN feedback \citep{Booth2009, Bahe2022}. Star formation is implemented using a Schmidt law with a gravitational instability criterion as detailed by \citet{Nobels2024}.
Another area of improvement for COLIBRE enabled by {\sc swift}, compared with other large-scale simulations, is in the combination of box size and mass resolution. For this work we use the `m6' mass resolution (mean gas and dark matter particle masses % resolution limits 
of $m_{\rm gas} = 1.8\times10^{6}$~M$_{\odot}$ and $m_{\rm DM} = 2.4\times10^{6}$~M$_{\odot}$, respectively) with a 200~cMpc box size (`L200m6'). This mass resolution comfortably allows for the sample selection of all MIGHTEE-HI detections considered here. While the COLIBRE suite includes both higher resolution and larger volume boxes, we do not consider these here. Unlike for \simba\ and \simbac, we only use the redshift $z = 0$ snapshot, as all other snapshots at higher redshift are more distant in redshift space from all MIGHTEE-HI detections considered here.   

COLIBRE uses the Spherical Overdensity and Aperture Processor \citep[{\sc soap};][]{McGibbon2025} Python package, which computes halo and galaxy properties from {\sc swift} simulations after being post-processed with the {\sc hbt-herons} subhalo finder \citep{ForouharMoreno2025}, a newer version of the Hierarchical Bound-Tracing ({\sc hbt}) subhalo finder \citep{Han2012}, HBT+ \citep{Han2018}.  
We use a 100~kpc aperture for all measurements, using the `exclusive\_sphere' aperture, which only considers particles inside the aperture that belong to the gravitationally bound subhalo, to avoid contamination by mass in a neighbouring galaxy. We note that using a smaller 50~kpc aperture does not significantly change our results, as also found by \citet{Oman2026}. %, although even smaller apertures can result in high \fhi-\ms galaxies being missed (see next section). 
Using an `inclusive\_sphere', which does not limit to particles in the subhalo, also does not noticeably change our selection results. %We note that this could be a factor for any differences between mock samples selected from \simbac\ and COLIBRE (see Section~\ref{sec:detection}). 
%In Section~\ref{sec:sampleselection} we briefly highlight the importance of this relatively large aperture size choice, which is reflected in our \simbac\ results in Section~\ref{sec:detection}.

\subsubsection{Population comparison}\label{sec:simcomp}

We compare the stellar mass \ms\ and global \HI\ gas fraction \fhi\ (\mhi/\ms) properties of all galaxies with substantial \mhi\ in \simba\ and \simbac\ (shown in purple and blue respectively throughout the manuscript) and COLIBRE (green) with our MIGHTEE-HI sample (Figure~\ref{fig:globalcompare}).  As we are only interested in galaxies containing gas that satisfy the mass resolution limit of the simulations used, we remove galaxies with log$_{\rm 10}$(\mhi/M$_{\odot}$)~$<$~8 from Simba-C 100~Mpc boxes, and log$_{\rm 10}$(\mhi/M$_{\odot}$)~$<$~7 from the \simbac\ high-resolution and COLIBRE boxes for this figure only, and compare with the MIGHTEE-HI sample of 337 galaxies (shown with diamond markers). Both simulations capture the lower-\fhi\ galaxies, but the combination of high \fhi\ and \ms\ (upper-right `shelf' in each figure, which also contains galaxies with the highest \mhi) shows that a few galaxies are not well matched. We have ensured these MIGHTEE-HI sources are not e.g. blended detections, and inspection of \ms\ against spectral line width W50 \citep[see figure 6 of][]{Oman2026} does not highlight any sources with unusally large spectral widths. 
This issue is slightly more prevalent for the general COLIBRE population, e.g. the few outliers around log$_{\rm 10}$(\fhi)~$\sim~0.5$, log$_{\rm 10}$(\ms/$M_{\odot}$)~$\sim~10$ -- $10.5$. These MIGHTEE-HI outliers are unusual but not unlike some \HI\ detections reported from other observational studies \citep[e.g. figure~2 of ][for the ALFALFA $\alpha$.40 sample]{Huang2012}. Their measurement uncertainties do not indicate that they are particularly unreliable. Therefore, any sample selection method will not give the same exact match in either of \simba, \simbac\ or COLIBRE for these specific galaxies. Otherwise, in this property space these pair of properties span the observed sample well. We note that MIGHTEE-HI, at low-$z$, does not have the rare most \HI-massive galaxies seen in large-area surveys due to the relatively small volume covered. MIGHTEE-HI Early Science covers a 7,000~Mpc volume \citep{Ponomareva2023} while DR1 increases coverage of the COSMOS field to ~35000~Mpc. \simba\ and \simbac\ volumes are over 25 times larger, while the L200m6 COLIBRE box used here has a volume $\sim$200 times larger. We also note that the simulated values of \ms\ are not derived in the same way as observations (through mock photometry/SED generation and fitting alongside dust attenuation); this level of treatment which we apply only to \HI\ through the construction of mock 21-cm spectral cubes (Section~\ref{sec:mockcubes}) is beyond the scope of this work.

\section{Mock sample selection and comparison}\label{sec:sampleselection}

%We currently lack BAGPIPES-derived measurements of SFR for sources in the early science catalogue of MIGHTEE-HI - 
We next select mock samples of MIGHTEE-HI galaxies from each simulation to examine differences in different selection methods.
For the early science catalogue of MIGHTEE-HI, SFR values were computed using the SED fitting code {\sc LePhare} \citep{Arnouts2011} which can have a 0.3~dex uncertainty for SFR (although we note that a subset have {\sc bagpipes} measures presented by \citealp{Varasteanu2025} and \citealp{Tudorache2026}). Higher confidence is available for the \ms\ measures for all MIGHTEE-HI sources considered here \citep[0.1~dex uncertainty;][]{Maddox2021}; as noted earlier for overlapping sources in the early science and DR1 catalogues we use \ms\ and \mhi\ values from DR1.  In the future, in addition to the sample by \citet{Maksymowicz-Maciata2026} for the COSMOS field, we will employ {\sc bagpipes} for SED fitting for all sources identified in newer MIGHTEE-HI observations of the XMM-LSS fields (and other MIGHTEE-HI fields) to those reported by \citet{Maddox2021}, but this is work in progress. Hence as an alternative to just selecting on \mhi, we consider both \fhi\ and \ms\ measures from observations for all MIGHTEE-HI sources considered here, and leave selection by SFR for future investigations.  

We make five sets of mock samples for two selection methods, where `Set 1' is the closest match (e.g. closest match in \mhi\ space), `Set 2' is the second closest, etc., to supply multiple mock samples that can be used. The methods are as follows:

\begin{itemize}
    \item \textbf{\mhi\ selection only}: Using the reported \mhi\ from MIGHTEE-HI we select five galaxies from each simulation (one for each mock `Set') that are closest in log$_{\rm 10}$(\mhi). 
    \item \textbf{\fhi-\ms\ selection}: In a two-parameter log-log space of \fhi\ and \ms\ we select the 30 closest galaxies by Euclidean 2-norm distance from the simulations to a MIGHTEE-HI galaxy. We then consider the \mhi\ values of those 30 simulation galaxies, and select the five closest in log$_{\rm 10}$(\mhi) to the observed log$_{\rm 10}$(\mhi) value from MIGHTEE-HI. This additional \mhi\ selection step can help avoid too great a mismatch in \mhi\ for the few outliers highlighted in Figure~\ref{fig:globalcompare}. 
\end{itemize}

We exclude galaxies where the difference in log$_{\rm 10}$(\mhi) is greater than 0.1~dex, which matches the uncertainty in \mhi\ measurements from MIGHTEE-HI. Only a few galaxies are excluded across the five sets of mock samples per simulation suite that we generate through the \fhi-\ms selection method. No galaxy is excluded (by design) due to this restriction by the \mhi-only selection method. We highlight that for \simba\ and \simbac\ we select from galaxies taken from both the 100~$h^{-1}$\,Mpc and high-resolution snapshot boxes combined, using the redshift closest to $z_{\rm HI}$ from MIGHTEE-HI. We do not exclude satellites. For COLIBRE we simply use the $z = 0$ L200m6 box.

%\begin{figure*}
%\centering{\includegraphics[width=0.49\linewidth]{Detectionfraction_apr26_all.png}}%
%\centering{\includegraphics[width=0.49\linewidth]{Detectionfraction_apr26_all_mhiselect.png}}
%\centering{\includegraphics[width=0.49\linewidth]{Detectionfraction_sep26_all_Simba.png}}%
%\centering{\includegraphics[width=0.49\linewidth]{Detectionfraction_apr26_all_SimbaC.png}}
%\centering{\includegraphics[width=0.49\linewidth]{Detectionfraction_apr26_all_COLIBRE.png}}
%\caption{Detection fraction rate through the {\sc SoFiA} algorithm, across all five sets, for \simba\ (left-top panel), \simbac\ (right-top panel) and COLIBRE (bottom panel) mock spectral-line cubes, as a function of expected \mhi\ from MIGHTEE-HI sources they are mocks of. Lighter circle points represent the \fhi-\ms-selection samples. Darker diamond points represent the \mhi-only samples. Regardless of selection method, mock galaxy cubes are generally well recovered despite median MIGHTEE-HI noise inserted into the mock cubes.}
%\label{fig:detfrac}
%\end{figure*}

\begin{figure*}
\centering{\includegraphics[width=0.33\linewidth]{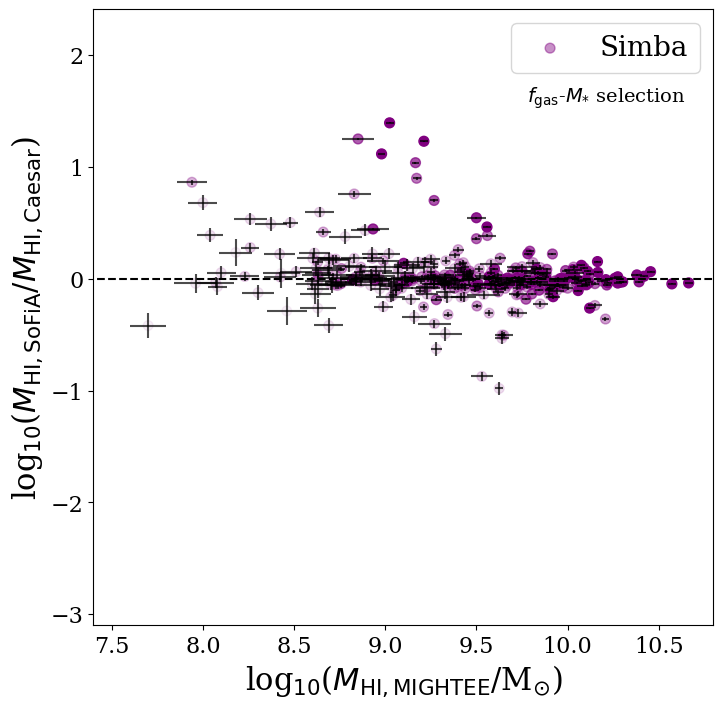}}%
\centering{\includegraphics[width=0.33\linewidth]{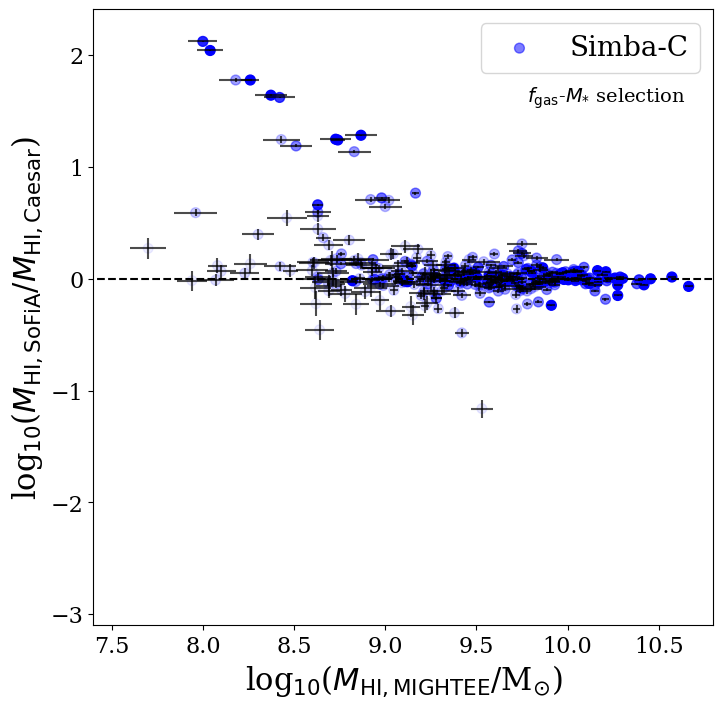}}%
\centering{\includegraphics[width=0.33\linewidth]{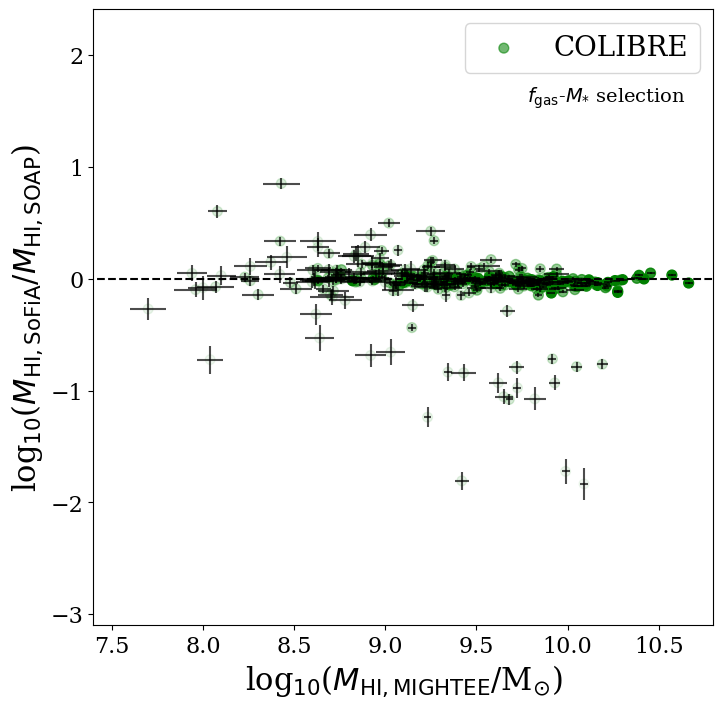}}
\centering{\includegraphics[width=0.33\linewidth]{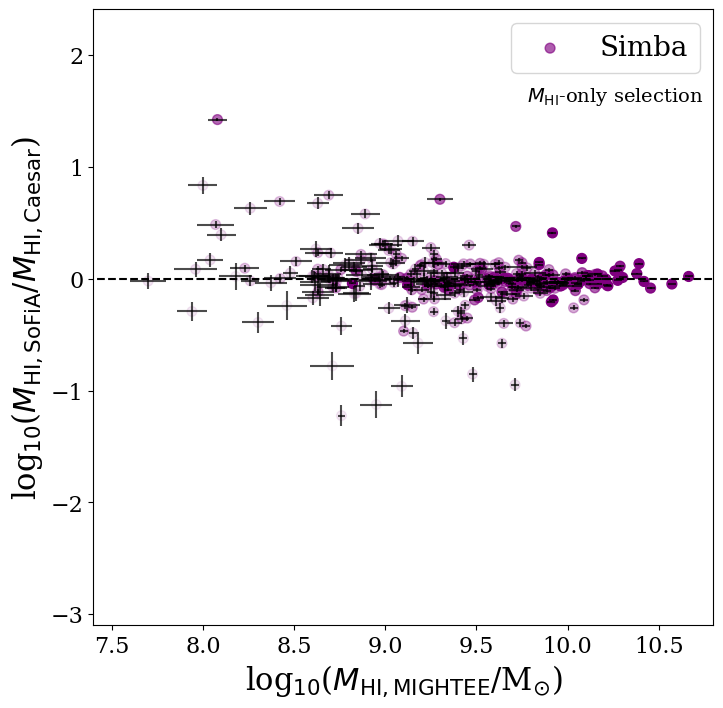}}%
\centering{\includegraphics[width=0.33\linewidth]{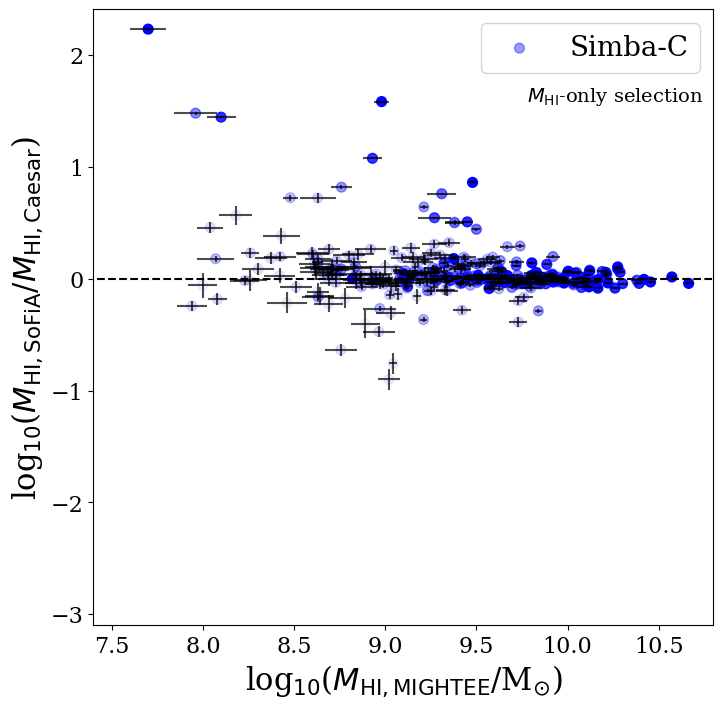}}%
\centering{\includegraphics[width=0.33\linewidth]{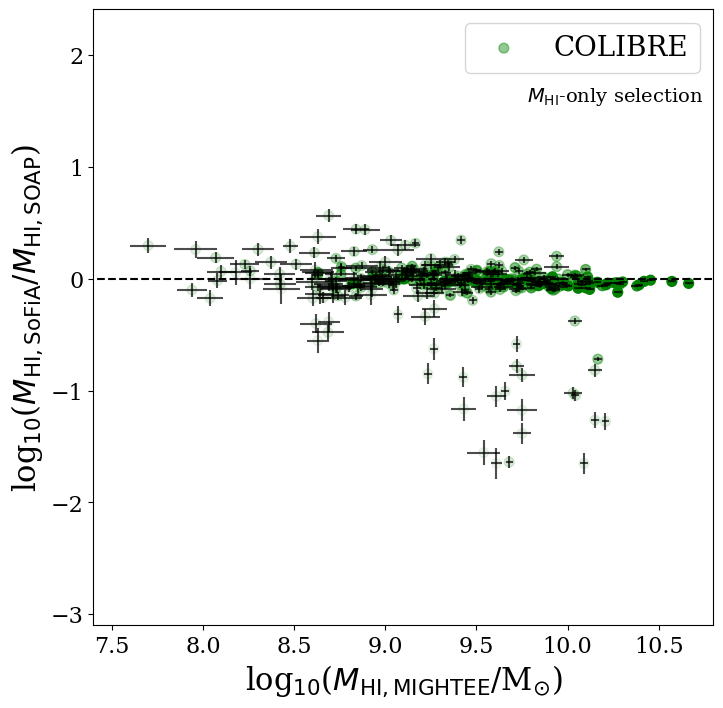}}
%\centering{\includegraphics[width=0.49\linewidth]{figures/MIGHTEE-HI_MockKAT_MHIcomp_Sept26_SIMBA.png}}%
%\centering{\includegraphics[width=0.49\linewidth]{MIGHTEE-HI_MockKAT_MHIcomp_COLIBRE_Sept26.png}}
%\centering{\includegraphics[width=0.49\linewidth]{MIGHTEE-HI_MockKAT_MHIcomp_Sept26_SIMBA_mhiselect.png}}%
%\centering{\includegraphics[width=0.49\linewidth]{MIGHTEE-HI_MockKAT_MHIcomp_COLIBRE_mhiselect_Sept26.png}}
\caption{Comparison of the log ratio of the {\sc SoFiA}-measured \mhi\ from the Set 1 mock cubes with noise, with the {\sc caesar}- or {\sc soap}-measured \mhi\ from the matched galaxy during mock sample selection, plotted against the input \mhi\ value from MIGHTEE-HI. Errors from the observations and {\sc SoFiA} are shown in error bars. The use of 100~kpc square apertures can at times include nearby companions, as seen in cases with positive log-ratios. Transparency of the points are set to 1 for sources with a {\sc SoFiA} signal-to-noice (SNR) of over three times the median {\sc SoFiA} SNR, and divided by this value otherwise (i.e. fainter sources are lower SNR {\sc SoFiA} detections on the mock cubes). The layout of panels is the same as previous figures. COLIBRE L200m6 mock cubes have a few outliers ($<6$~per~cent) with low log$_{10}$($M_{\rm HI,{\sc SoFiA}}$/$M_{\rm HI,SOAP}$) ratios - sources which have been unsuccessfully detected in full by {\sc SoFiA}. Both \simba\ and \simbac\ instead have a few sources with higher ratio values, which have lower \mhi\ values (log$_{\rm 10}$($M_{\rm HI}$/M$_{\odot}$)~$\leq$~9). These cases are attributed to noise affecting {\sc SoFiA} algorithm with the current parameters used. %, and have the best agreement from the \mhi-only selection method. 
%While this selection method results in few under-reported galaxies for \simba, more \HI\ mass is generally found for these \simbac\ mock galaxies.
}
\label{fig:mhicomp}
\end{figure*}

%\begin{figure*}
%\centering{\includegraphics[width=0.49\linewidth]{MIGHTEE-HI_MockKAT_MHIcomp_Sept26.png}}%
%\centering{\includegraphics[width=0.49\linewidth]{MIGHTEE-HI_MockKAT_MHIcomp_mhiselect_Sept26.png}}%
%\caption{As in Figure~\ref{fig:mhicomp}, but for \simbac, where left gives the \fhi-\ms\ selection method and right the \mhi-only method. A clear discrepancy is seen in the mock cube mass with respect to the observed or selected mass from {\sc caesar} for \simbac.}
%\label{fig:mhicomp2}
%\end{figure*}

In Figure~\ref{fig:2paramsampleselection} we show \fhi\ versus \ms\ for our MIGHTEE-HI sample (diamonds) against \simba\ and \simbac\ galaxies using the \fhi-\ms\ method. The simulation points (circles) highlight the effect of requiring two different resolution snapshots to be used (the vertical `line' or separation at log$_{\rm 10}$($M_{*}$/$M_{\odot}$)~$\sim$~8.76, which are not perfectly calibrated with each other. No such effect is seen for COLIBRE (green circles), which also shows a tighter spread of the 30 selected simulated galaxies for each MIGHTEE galaxy than \simbac. This tighter spread is entirely attributed to the larger volume; the L100m6 box (factor of 8 smaller volume than the L200m6 box we use here) shows a similar spread around each MIGHTEE-HI point as seen for \simba\ and \simbac. As evident from Figure~\ref{fig:globalcompare} however, there is a more apparent deficit of galaxies in COLIBRE occupying the same parameter space of high-gas fraction and high-stellar mass detections seen in MIGHTEE-HI galaxies. This is however a minor issue as less than 2~per~cent of galaxies are poorly matched. %In Figure~\ref{fig:30kpcaperture} we show the same figure but for COLIBRE (in green). The same effect of the upper-right shelf feature being missed by the matched galaxies for \simba\ and \simbac\ is seen here, albeit for a few more points. Otherwise, the spread of the 30 closest galaxies per MIGHTEE-HI source in this 2D parameter space is greatly reduced for COLIBRE, due to a larger box and hence larger galaxy sample size.

%highlight the differences when instead of a 100~kpc aperture used through SOAP (bottom panel) show the results for a 30~kpc aperture (top panel). The effect becomes pronounced at the high \mhi\ end, which occupies the upper right `shelf' in the \fhi-\ms\ plane. \HI\ mass outside of the 30~kpc aperture centred on each galaxy's centre-of-mass is effectively being missed (or else a more compact galaxy is picked in regards to the extent of its \HI\ content). This may also affect less massive galaxies too, where only more compact galaxies would be selected, in place of those with extended features seen in observations, such as tidal tails which can be found beyond 30~kpc but still be associated with that galaxy.  Therefore, any resulting mock spectral-line cube for a 30~kpc aperture selection may result in less \mhi\ being captured. %This is suspected to drive one of the results for \simbac\ mock cubes shown in Section~\ref{sec:detection}. 

The spread in \mhi\ for the 30 closest galaxies in \fhi-\ms\ space is shown in Figure~\ref{fig:delMHI} for each simulation, where the difference in \mhi\ ($\Delta$log$_{\rm 10}$(\mhi) = log$_{\rm 10}$(observed MIGHTEE-HI \mhi) - log$_{\rm 10}$(simulated galaxy \mhi) is plotted against the observed \mhi\ from MIGHTEE-HI. %(We find similar results between \simba\ and \simbac, and so only show the latter for brevity). 
%The top and bottom rows of panels are identical; the latter shows a zoomed-in range of $\Delta$log$_{\rm 10}$(\mhi) of $\pm$~0.2~M$_{\odot}$. 
%Left panels as before in blue are for \simbac\ and right panels (green points) are for COLIBRE. Each red vertical line displays the range of $\Delta$log$_{\rm 10}$(\mhi) for each matched MIGHTEE-HI galaxy, with the median point (circle) coloured by the \simbac\ or COLIBRE specific star formation rate (sSFR = SFR/\ms). 
\simba\ and \simbac\ selected galaxies through this method span a greater range of \mhi\ than COLIBRE, which we attribute to the greater number of galaxies in the larger volume COLIBRE box (similar results are instead seen for the L100m6 box). At the low observed \mhi\ end, we also see a trend of \simbac\ galaxies having higher median masses than their observed MIGHTEE-HI counterpart, while at the high end for all three simulations the simulated galaxy is too low in \mhi\, slightly more often for COLIBRE galaxies. Ergo, any comparison using these MockKATs samples will need to be done with caution when considering the most massive in \mhi.  No apparent trend was seen for these effects with SFR or sSFR.

For each set of five mock samples we create (Set 1 -- 5), we compare their general properties with those measured observationally for MIGHTEE-HI. %We again find similar distributions, unsurprisingly, between \simba\ and \simbac, so we exclude \simba\ plots here. 
In Figures~\ref{fig:comp_mhiVms}, \ref{fig:comp_sfrVms} and \ref{fig:comp_ageVms} we plot \mhi, SFR, and stellar age against \ms\ respectively. Red diamonds show the MIGHTEE-HI observed measurements, with their uncertainties given as grey error bars. The five mock Sets are shown in purple/blue/green for \simba/\simbac/COLIBRE, respectively. The top row shows the mock Sets selected by the \fhi-\ms\ selection method, and the bottom row from \mhi\ matching only. The running median for both observations and each simulation is given in a similar colour to their points, with the standard deviation shown as vertical error bars in each bin. In the bottom panel of each row of figures, we give the observed minus the simulated Sets' running medians, to better show differences between simulated Sets and the observed values.

Considering Figure~\ref{fig:comp_mhiVms} (log-log \mhi-\ms), we see that the two-parameter selection method for each simulation selects galaxies well-matched to their observed counterpart. The scatter is again remarkably tight for COLIBRE mock galaxies selected in this way (attributed to the larger simulation box volume used). However, despite this larger volume, all simulations struggle with providing good matches for the upper-left shelf of galaxies (a combination of higher \mhi\ and \fhi, the latter which the points are coloured by). To confirm the few outliers do not dominate, a 2-D Kolmogorov–Smirnov (K-s) 2-sample test using the public code \textsc{ndtest}\footnote{Written by Zhaozhou Li, \url{https://github.com/syrte/ndtest}.} finds that the \mhi-\ms\ distributions from all simulations cannot be distinguished from the MIGHTEE-HI sample considered here, when the simulated sample is selected by \fhi-\ms.

The same cannot be said for galaxies simply selected by nearest (or 2nd-nearest, etc.) \mhi\ values from the simulations (bottom row). A much wider spread is seen in stellar mass for both simulations, particularly for COLIBRE whose higher mass resolution allows for lower-stellar mass galaxies to be picked, and these are not found to agree with 2D K-S tests. \simba\ and \simbac, in comparison, is restricted to the mass resolution limit of the `high resolution' box we use alongside the 100~Mpc box. We also see a downturn in the median \mhi\ for the highest stellar masses in \simbac\ with this \mhi-only selection method, which is not as prominent for the other simulations ($>1\sigma$ difference in the highest \ms\ bin between the running medians, albeit noting the lack of high \ms\ sources within these MIGHTEE-HI samples). While \mhi\ is well matched by design, the stellar mass and in turn the gas fraction is not. Therefore, any differences between e.g. baryonic Tully-Fisher relations for mock samples derived from \simbac\ in future work could be attributed to such effects. COLIBRE's distribution of \mhi-only selected points differ, with a few with lower stellar masses than seen for the MIGHTEE-HI counterparts (allowable by the greater mass resolution used here), which also may introduce subtle effects. We highlight that \citet{Oman2026} found that COLIBRE reproduces the ALFALFA Tully-Fisher and baryonic Tully-Fisher relations when using well-resolved COLIBRE galaxies ($\approx$100 or more stellar particles), except at the high-mass end.  As MIGHTEE-HI is essentially flux-limited in \HI\, it is reasonable to expect that matching just in \HI\ within simulations would give a similar spread to observed properties; however, minor differences do arise, perhaps due to the much larger volume these simulations span relative to the observations used for MIGHTEE-HI sources we consider, resulting in a wider range of \mhi--\ms. 
%This is again driven by the smaller volume of the \simba\ and \simbac\ boxes used; this difference disappears when the similar (in volume) L100m6 box is used with respect to the \simba\ boxes.

The differences between the selection methods are less pronounced, but nonetheless evident, when considering the logarithmic SFR against \ms\ (Figure~\ref{fig:comp_sfrVms}). %In both cases there are higher SFRs reported for MIGHTEE-HI, which may be simply unreliable measurements for a handful of galaxies that should be ignored. 
%There is a clear relation for the simulations which does match the bulk of MIGHTEE-HI SFR-\ms\ measurements. 
We note that here we only show the subset of MIGHTEE-HI galaxies with SFR from {\sc bagpipes}, and at the higher stellar mass end large uncertainties can be seen. These {\sc bagpipes}-derived SFRs are also within the last 100~Myr, as opposed to instantaneous SFRs from the simulations, where the former can overestimate the SFR \citep{Boquien2014}; however, results do not noticeably differ when using 100~Myr time-averaged SFRs from {\sc soap} values for the COLIBRE L200m6 box. 
A small, yet distinct, population of galaxies appears with lower SFR at the higher stellar mass end (log$_{\rm 10}$(\ms/$M_{\odot}$)$~>~10$), for all simulations for samples selected by just matching in \mhi. There is a smaller set of these found when selecting by \fhi-\ms\ first. These galaxies are also the lowest in \fhi\ for the sample, and so are evidently excluded when selecting on relatively higher gas fractions to match a sample of \HI-rich galaxies seen in MIGHTEE-HI, resulting in a slightly better match ($<1\sigma$ difference in running medians). This subset is a minority of the mock galaxies for either simulation in SFR-\ms\ space. This effect at the higher-\ms\ end is also seen in the study by \cite{Tudorache2026} (see figures 13 and 14 of that work). The scatter in the bulk population is higher for the \mhi-only selection method, as expected when not purposefully selecting galaxies in multiple parameters. 2D K-S tests indicate all simulated MockKATs samples differ in SFR-\ms\ space. Future measures of SFR for larger MIGHTEE-HI samples through {\sc bagpipes} will be investigated, particularly for samples selected by their SFR properties. 

As highlighted in section~3.2.3 and figure~7 of the COLIBRE \HI\ study by \citet{Oman2026}, deep FAST observations \citep{Li2026} find a population of massive (10$^{10}~<~$\ms/M$_{\odot}$~$<~10^{11.2}$) quiescent galaxies has low gas fractions (below 10$^{-2.4}$), which is seen across all three simulations (especially when only selecting by \mhi) but not by MIGHTEE-HI. It may be that these galaxies have not been in the MIGHTEE-HI fields observed and analysed to date which have not targeted large galaxy clusters, while the work presented by \citet{Li2026} specifically targeted massive quiescent galaxies. Consideration of these effects in mock samples of larger all-sky surveys such as WALLABY would be worth investigation.

%, but the trend is nonetheless evident for both.

Figure~\ref{fig:comp_ageVms} gives the mass-weighted stellar age from the simulations against stellar mass. We do not include {\sc bagpipes}-derived estimates of the stellar ages for the MIGHTEE-HI sources here. \simba\ and \simbac\ in both selection methods have more galaxies with younger stellar ages ($<3$~Gyr) than COLIBRE, which has barely any regardless of stellar mass. \simbac\ mass-weighted stellar ages lie between \simba\ and COLIBRE mock sample values at all but the highest stellar masses, where they are closer to COLIBRE.  All simulations contain galaxies which trend more obviously to older stellar ages from the \mhi-only selection method, reflected in the correspondingly lower gas fractions of those galaxies. As with the SFR-\ms\ relation, these galaxies are excluded when we try to match for relatively higher \fhi\ galaxies in the simulation population. COLIBRE also has an excess of older stellar ages in the dwarf galaxy regime, relative to \simbac\ (as well as \simba). These could be a population of quenched galaxies, which would also be more prevalent in a larger volume as used here for COLIBRE, which spans $\sim$200 times more volume than this sample and so samples higher overdensities and more extreme environments than those covered by MIGHTEE-HI thus far. The higher mass resolution of COLIBRE could hence play a role in this stellar age distribution.

\section{Mock spectral-line cubes}\label{sec:mockcubes}

In this section we describe the mock spectral cube creation process and resulting data cubes, and analysis of derived \mhi\ properties for each selection method.

\subsection{{\sc mochi} cubes}\label{sec:mochi}

The {\sc mochi} tool \citep[Mock Observation Cubes in \HI;][]{Perron-Cormier2025} is similar to the more established {\sc martini} \citep[Mock Array Radio Telescope Interferometry of the Neutral ISM;][]{Oman2024} tool for creating mock spectral-line datacubes from simulations. An advantage of {\sc mochi} over previous versions of {\sc martini} includes the removal of particle `shot' noise from corresponding spectral-line datacubes through its Scanline Tracing method \citep{Perron-Cormier2025}, as well as a substantial reduction in computational time. When run upon a simulation, {\sc mochi} first identifies gas particles and determines, based on the simulation, how much of the gas mass is in the \HI\ form \citep{Perron-Cormier2025}. %These particles can be optionally saved separately to a Python {\sc numpy} array. 
It then can convert the particles into a spectral-line cube, convolving with a user-defined radio beam, noise, and spectral resolution. 
The resulting measures of \mhi\ and spectral-line widths in following sub-sections of our mock galaxies do not differ significantly when using either {\sc mochi} or {\sc martini}. While a complete reconstruction of all MeerKAT observational effects (e.g. sidelobes) or consideration of uv-coverage of mock observations would be desirable for even closer comparisons of these mocks with simulations, these are not currently features of either {\sc mochi} or {\sc martini}.

%\subsection{Cube creation}\label{sec:cubemake}

Having identified the IDs of the mock \simbac\ and COLIBRE galaxies for each corresponding MIGHTEE-HI galaxy, we use these IDs for identifying the centre of mass and hence position of the simulation box to create a spectral-line cube around, using a 100~kpc square aperture. For COLIBRE galaxies, we include a turbulent particle velocity dispersion component in the {\sc mochi} cubes which slightly widens the spectral-line profiles (not available for the other simulations, so their spectral-line profiles are artificially slightly too narrow). The \HI\ redshift of the corresponding MIGHTEE-HI source is converted into a distance for the mock galaxy when the cube is created. We also set the inclination of the galaxy, calculated based on the angular momentum vector of gas particles, to match what was measured for its corresponding MIGHTEE-HI galaxy. We assume a (circular) radio beam typical of MIGHTEE-HI higher-resolution cubes of size 11.7", and a spectral-line resolution of 5.5~km\,s$^{-1}$, akin to the current standard spectral-line mode of MeerKAT, the data reduction detailed by \citet[][see table 2 of that work -- we note that \citealp{Maksymowicz-Maciata2026} uses the slightly lower resolution 15.5" cubes, but from separate runs at this lower resolution we do not find that results in this subsection change based on this choice]{Heywood2024}, and the datasets presented by \citet{Maksymowicz-Maciata2026}. We produce cubes both with and without noise; in the former case, noise is added to the cubes before beam convolution, where the noise is consistent with the median value of 74~$\mu$Jy~beam$^{-1}$~channel$^{-1}$ for MIGHTEE-HI observations \citep{Heywood2024}. 

%\textcolor{red}{Optional - worth adding a couple examples of moment 0 maps for both Simba-C and COLIBRE mocks? Spectra?}

\subsection{Analysis of the mock \texorpdfstring{\HI}{HI} datacubes}\label{sec:detection}

To determine how our mock spectral-line datacubes compare with observed results, we run the Source Finding Algorithm \citep[{\sc SoFiA};][]{Serra2015,Westmeier2021} on our mock cubes convolved with the median MIGHTEE-HI noise. While we note that the MIGHTEE-HI source catalogue presented by \citet{Maksymowicz-Maciata2026} had source finding done through the Line Emission Source-Hunting Integrator ({\sc leshi}) algorithm, for more straightforward analysis and readily computed \HI\ properties from the mock cubes we opt to use {\sc SoFiA}. We use the same {\sc SoFiA} parameters given in appendix A of \citet{Maksymowicz-Maciata2026}. The vast majority of our mock cubes are detected by {\sc SoFiA} in the noise-injected cubes, with even the lower \mhi\ galaxies (log$_{\rm 10}$(\mhi/M$_{\odot}$)~$<~8.5$) still detected over 93~per~cent of the time, regardless of simulation or selection method. Inspection of both noiseless and noise cubes confirms the few sources not detected are when \HI\ flux of the mock galaxies is comparable to the median MIGHTEE-HI noise level used. 

\subsubsection{\texorpdfstring{\mhi}{MHI} comparison}

We next compare the {\sc SoFiA}-measured \mhi\ values of our mock cubes to the MIGHTEE-HI observed measurements, this time for `Set 1' only (the closest-matching Set in \mhi\ from each selection method, for each simulation) rather than all five mock Sets. We remind the reader that even in the \fhi-\ms\ selection samples, only sources with a log \mhi\ value different by $<\pm$0.1~dex to the MIGHTEE-HI measurement were retained for mock cube creation. In Figure~\ref{fig:mhicomp} we show these comparisons for Set 1 of the two selection methods per simulation, where the log of the ratio of the {\sc SoFiA}-derived \mhi\ value to the {\sc caesar} or {\sc soap} value is plotted against the input MIGHTEE-HI \mhi\ measurement. Points with higher transparency have a lower {\sc SoFiA}-measured signal-to-noise (SNR) from the mock cube (with no transparency requiring an SNR of at least three times the median value for the Set as measured by {\sc SoFiA}). In each case the \mhi\ method is generally reliably recovered.  %Less scatter is seen for COLIBRE sets of mock cubes. This is not surprising considering closer matches in log \mhi\ is seen for this selection method (Figure~\ref{fig:delMHI}). %We do note a few more outliers below the 1:1 line (dashed) for COLIBRE (i.e. lower masses in the {\sc SoFiA}-measured \HI\ masses), which is attributed to cases where {\sc SoFiA} has struggled to recover the full galaxy, but this only accounts for a few percent of the sample. 
For noiseless mock cubes (in practise very low noise cubes - {\sc SoFiA} requires a non-zero background noise in a spectral-line cube to compute the statistics it uses for source detection), the scatter for both \simba\ and COLIBRE mocks in recovered \mhi\ reduces further (within 0.2~dex).

\begin{figure*}
\centering{\includegraphics[width=0.33\linewidth]{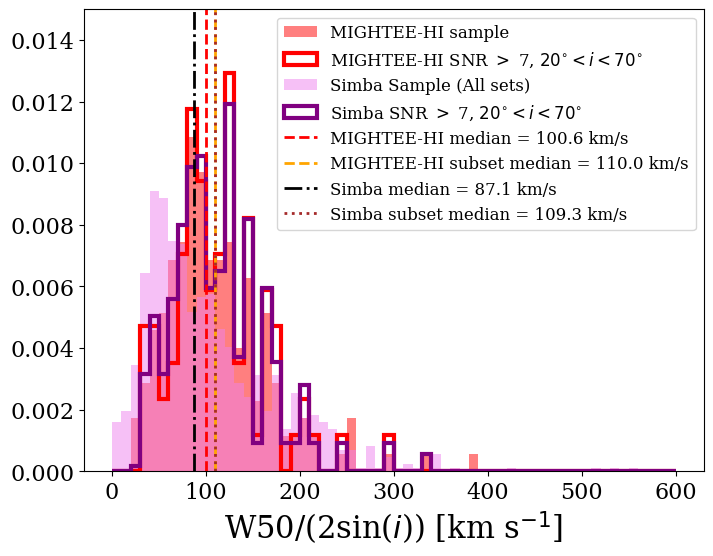}}%
\centering{\includegraphics[width=0.33\linewidth]{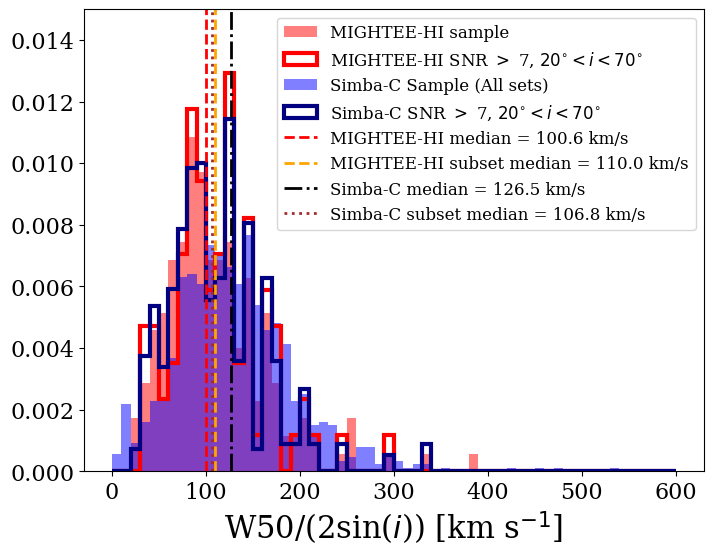}}%
\centering{\includegraphics[width=0.33\linewidth]{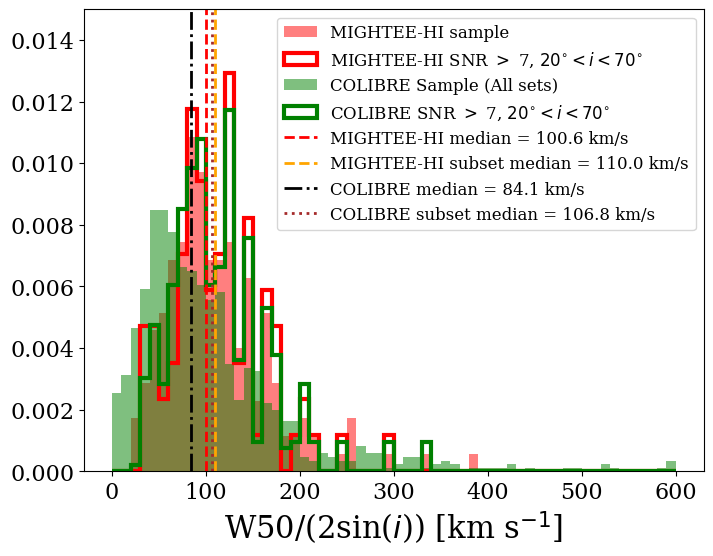}}
\centering{\includegraphics[width=0.33\linewidth]{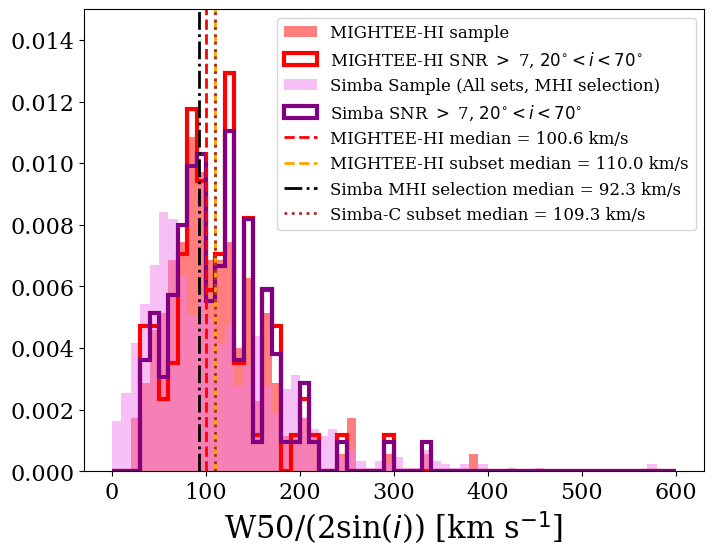}}%
\centering{\includegraphics[width=0.33\linewidth]{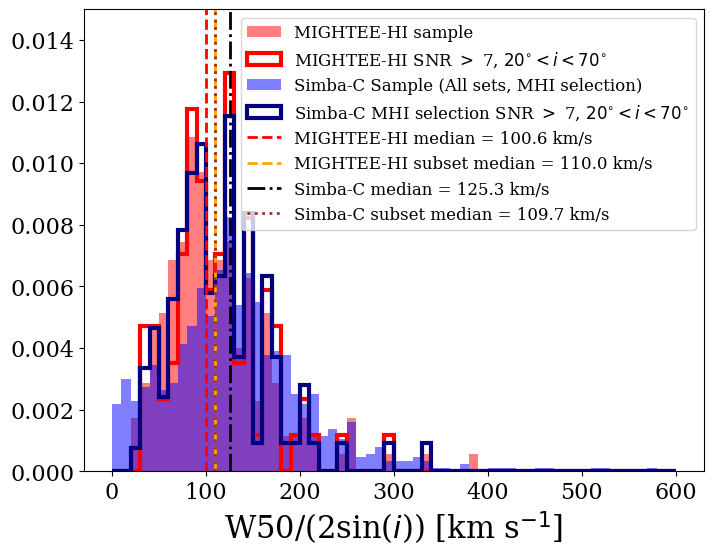}}%
\centering{\includegraphics[width=0.33\linewidth]{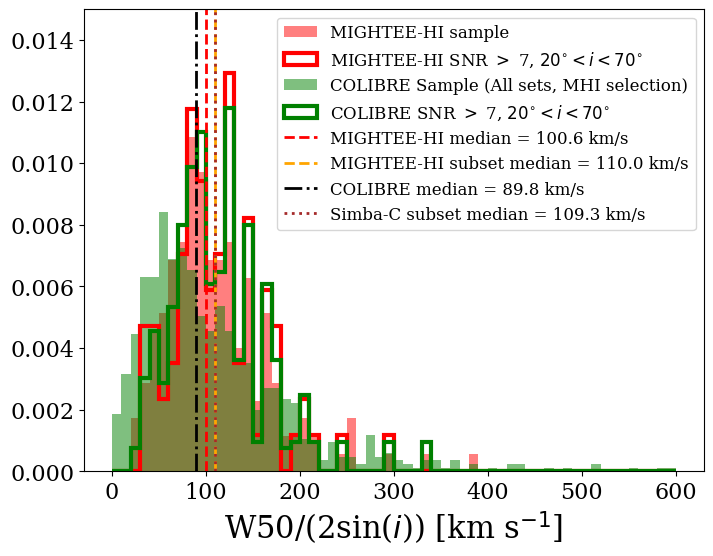}}
%\centering{\includegraphics[width=0.49\linewidth]{W50_comp_all_simba.png}}%
%\centering{\includegraphics[width=0.49\linewidth]{W50_comp_all_colibre.png}}
%\centering{\includegraphics[width=0.49\linewidth]{W50_comp_all_simba_mhiselect.png}}%
%\centering{\includegraphics[width=0.49\linewidth]{W50_comp_all_colibre_mhiselect.png}}
%\centering{\includegraphics[width=0.49\linewidth]{W50_comp_all_simbac.png}}%
%\centering{\includegraphics[width=0.49\linewidth]{W50_comp_all_simbac_mhiselect.png}}
\caption{Density histograms of all five Sets of the inclination-corrected {\sc SoFiA}-measured W50 spectral-line widths from mock cubes of \simba, \simbac, and COLIBRE galaxies, compared against values reported for the MIGHTEE-HI sample used here that originated from \citet[][red]{Maksymowicz-Maciata2026}. Full sets are filled density histograms, while subsets of each with SNR~$>$7 and inclinations between $20^{\circ} < i < 70^{\circ}$ are open histograms. Legends indicate which selection method is used; the layout is consistent to previous figures. Median values for each density histogram are also given as vertical lines. }
\label{fig:w50comp}
\end{figure*}

\begin{figure*}
\centering{\includegraphics[width=0.33\linewidth]{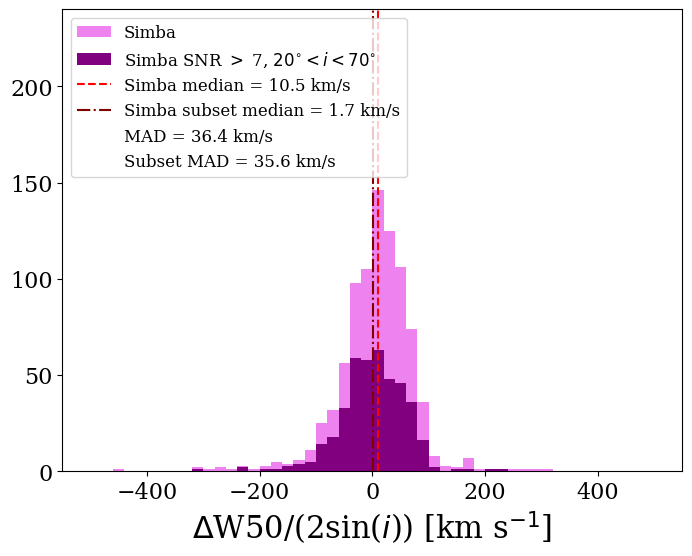}}%
\centering{\includegraphics[width=0.33\linewidth]{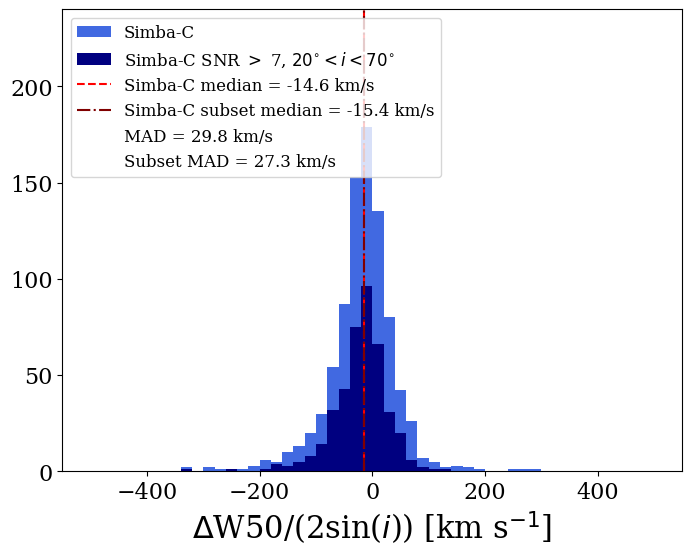}}%
\centering{\includegraphics[width=0.33\linewidth]{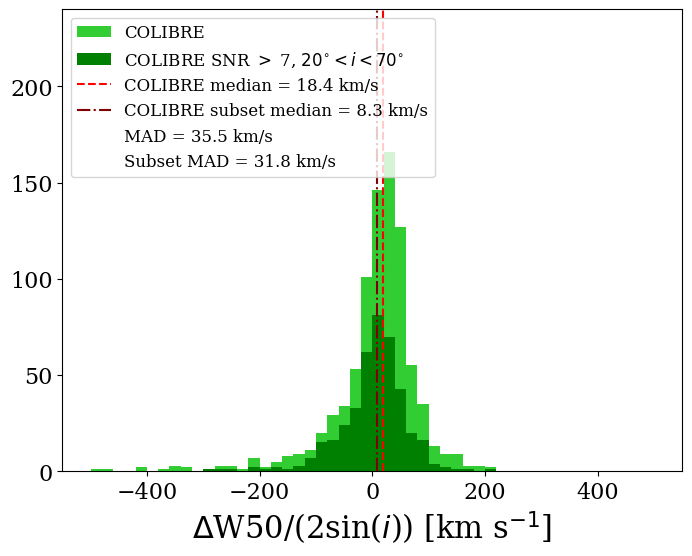}}
\centering{\includegraphics[width=0.33\linewidth]{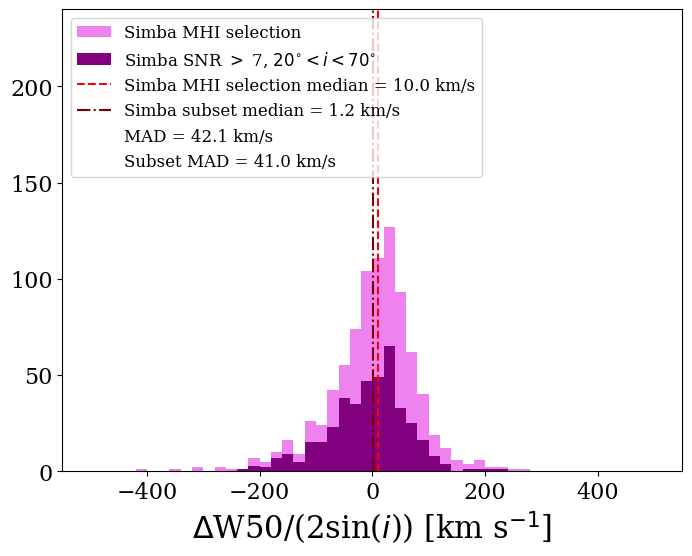}}%
\centering{\includegraphics[width=0.33\linewidth]{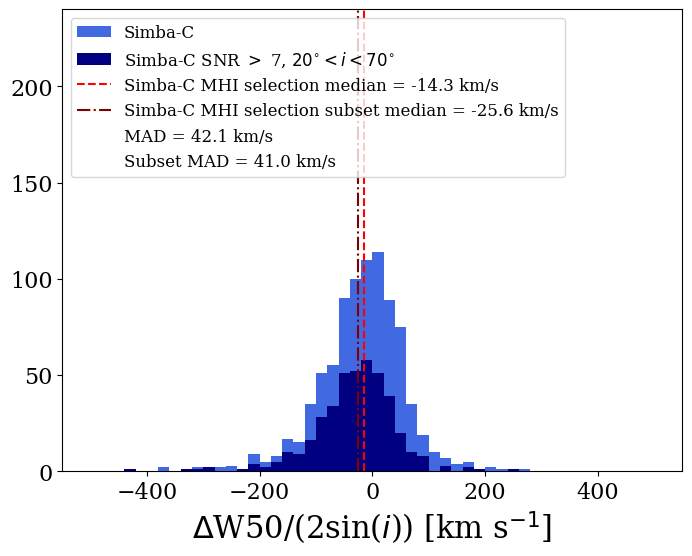}}%
\centering{\includegraphics[width=0.33\linewidth]{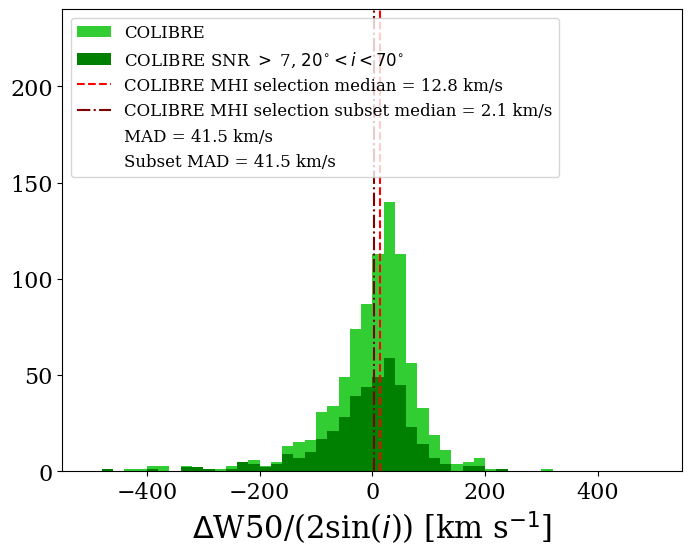}}
%\centering{\includegraphics[width=0.49\linewidth]{DeltaW50_comp_all_simba.png}}%
%\centering{\includegraphics[width=0.49\linewidth]{DeltaW50_comp_all_colibre.png}}
%\centering{\includegraphics[width=0.49\linewidth]{DeltaW50_comp_all_simba_mhiselect.png}}%
%\centering{\includegraphics[width=0.49\linewidth]{DeltaW50_comp_all_colibre_mhiselect.png}}
%\centering{\includegraphics[width=0.49\linewidth]{DeltaW50_comp_all_simbac.png}}%
%\centering{\includegraphics[width=0.49\linewidth]{DeltaW50_comp_all_simbac_mhiselect.png}}
\caption{$\Delta$W50 (observed [MIGHTEE-HI] values -- mock [{\sc SoFiA}-measured] values) for mock \HI\ datacubes for \simba, \simbac, and COLIBRE L200m6. The arrangement is identical to Figure~\ref{fig:w50comp}. Darker histograms represent the subset of {\sc SoFiA} detections with a signal-to-noise ratio (SNR) greater than 7, and inclinations $i$ between $20^{\circ} < i < 70^{\circ}$ degrees (set as the measured inclination of the observed MIGHTE-HI galaxy these mocks imitate). Red and maroon lines give the median $\Delta$W50 values for the full 5 Sets and subsets respectively matched with DR1 galaxies, that for the subset also have a MIGHTEE-HI SNR~$>$~7. }
\label{fig:deltaw50comp}
\end{figure*}

A few outlier points below the 1:1 line (dashed) for the COLIBRE mock galaxies are seen with higher \HI\ masses observationally. For these galaxies which have a lower SNR (and are also seen at greater distances for this MIGHTEE-HI sample), {\sc SoFiA} identified only some of the \HI\ flux in these mock cubes, with noise contributing to the failure to discern the source in full. %with the rest attributed to a separate galaxy source excluded by {\sc SoFiA} in the resulting measurements. 
This only affects $<$6~per~cent of the mock COLIBRE sample, and so any analysis of mock samples which wishes to incorporate noise can safely remove these sources where \mhi\ accuracy is a priority. For smaller deviations from the dashed line indicating good agreement, some of the MIGHTEE-HI sample we use here comes from poorer spectral resolution data \citep[by a factor of 8 with respect to the sample presented by][and our mock cubes]{Maksymowicz-Maciata2026}, which could result in a higher \mhi. While we have removed sources from the DR1 sample that were flagged as blended or confused, some may have been missed from the spectral axes which could also contribute to higher or lower \mhi\ values from the spectral cubes than expected. 

%For the \mhi-only selection method, we see similar results for both simulations. \simba\ mock galaxies have a slightly tighter spread in the \mhi\ comparison and do not appear to have as large a scatter as before at the lower-mass end, but overall still fall below the 1:1 relation due to the limited aperture size. This effect appears to be slightly stronger at the higher mass end but otherwise scales consistently with \mhi. COLIBRE mock galaxies have similar \mhi\ values to observed MIGHTEE-HI masses as before, with only a small percentage with \mhi\ significantly lower than the observed sample they are based upon once again. 

Both \simba\ and \simbac\ have a few outliers with the opposite issue: a positive log-\mhi-ratio value where {\sc SoFiA} has greatly over-measured the amount of flux expected. In these cases, a high SNR is reported by SoFia, and typically lower \mhi\ from MIGHTEE-HI (and hence {\sc caesar}) was used. Inspection of these cases confirms that nearby gas-rich sources captured within the 100~kpc aperture for the {\sc mochi} cubes had been attributed by {\sc SoFiA}, and the true target is closer to expectations.

\subsubsection{Spectral width comparison}

In Figure~\ref{fig:w50comp} we compare the {\sc SoFiA}-derived W50 spectral line widths for all five Sets of mock \simbac\ and COLIBRE galaxies that were matched with a MIGHTEE-HI galaxy with a W50 measure from \citet{Maksymowicz-Maciata2026}, the higher-spectral resolution sample (magenta histograms; 175 galaxies, so mock sample `Sets' 1 -- 5 extend up to 875 galaxies). We note that the W50 values from \citet{Maksymowicz-Maciata2026} come from Busy functions first being fit as per equation four of \citet{Westmeier2014}, and so more in-depth analysis with MockKATs samples may wish to consider further steps than this more simplistic comparison. We also correct the spectral-line width for inclination, noting that the mock galaxy cubes are set to have the same inclination as the MIGHTEE-HI galaxy they were matched to - conclusions do not change much when forgoing this inclination correction. %Further investigations into the effects of inclination in mock samples are left for future work, but we highlight that minor differences could be attributed to this. 
Matching the arrangement of previous figures, \simba\ density histograms are in left-hand-side panels in violet, \simbac\ in blue in centre panels, and COLIBRE on the right in green, and with the \fhi-\ms-selection methods on the top row and the \mhi-only selection in the bottom row. These are compared to the inclination-corrected W50 values from \citet{Maksymowicz-Maciata2026} in red. Unfilled histograms give a subset with a SNR~$>$~7, and galaxies with more extreme inclinations removed ($20^{\circ} < i < 70^{\circ}$), to diminish the effects of noise or bias introduced by face-on and edge-on galaxies. From the MIGHTEE-HI DR1 set used here, we are left with 85 galaxies. Note that we are comparing five Sets of mock samples that were matched to DR1 galaxies so any gaps in the observed W50 distribution histograms is hence filled in due to a far larger sample. Median values are given in the legend and plotted as vertical dashed or dot-dashed lines. 

First we consider the filled density histograms (before SNR and inclination cuts). The \simba\ and COLIBRE distributions are similar to each other, with a slight excess at lower spectral line widths compared to the observational sample. This excess is slightly enhanced for an alternate set of COLIBRE mock cubes that we tested which do not have a turbulent velocity dispersion component incorporated. The \mhi-only selection method also results in slightly higher median W50 values for mock cubes from these simulations. In contrast, the distribution for \simbac\ is shifted to larger values on average. To quantify this, we conducted two-sample K-S tests. In each case, the null hypothesis (i.e. that the corrected W50 distribution from each collection of mock cubes does not differ from the MIGHTEE-HI DR1 sample) is rejected to an $\alpha$ level of 0.001 (with corresponding $p$-values of $<0.01$). 

When considering the unfilled histograms where we remove lower SNR detections and/or high or low inclination sources, despite the medians being higher, we find closer agreement, both visually (e.g. no excess spectral-line widths below 30~km\,s$^{-1}$) and quantitatively. 2-sample K-S tests on these subsets are unable to reject the null hypothesis to an $\alpha$ level of 0.01. While this might not remain the case with future MockKAT samples that have several hundred high SNR detections, for this subset the mock sample distributions of inclination-corrected spectral-line widths agree.

%Broadly speaking, despite the issues identified above with the {\sc SoFiA}-derived \mhi\ values for \simbac, the W50 distributions for \simbac\ agree decently in W50, with a slight increase in lower W50 values found for the \mhi-only selection method, and a smaller peak distribution between $\sim$80-220~km\,s$^{-1}$. We note that \simbac\ results from future MockKATS samples that has no clear discrepancy in the \mhi\ values from {\sc caesar} should result in more massive \mhi\ galaxies, and hence wider spectral-line profiles, and in turn larger measures of W50. The distribution will hence shift to the right and may find better agreement with observed MIGHTEE-HI spectral-line widths (or overshoot). 

%The \simba\ mock cubes have a slightly closer match to the observed distribution, with the main difference being the absence of $\sim$200~km\,s$^{-1}$ widths - there is a slight tendency for more narrow widths (e.g. $\sim$100~km\,s$^{-1}$). In comparison, the COLIBRE mocks have a clearer trend towards lower W50 values; this is despite the good agreement found in \mhi\ demonstrated in Figure~\ref{fig:mhicomp}. This applies for both selection methods as well, suggesting that while the amount of \mhi\ in COLIBRE galaxies is well matched, their gas distributions may differ to what is found observationally. 

To further compare this, in Figure~\ref{fig:deltaw50comp} we show the difference in the inclination-corrected W50, $\Delta$W50 (observed [MIGHTEE-HI] values -- mock [{\sc SoFiA}-measured] values) for these mock cubes. Positive inclination-corrected $\Delta$W50 therefore means the mock cube has a narrower W50 value than the MIGHTEE-HI DR1 galaxy it was selected to match. The arrangement of panels with simulation samples and selection methods is akin to Figure~\ref{fig:w50comp}. Darker histograms are for the subset of mock cubes with a higher SNR of $>7$, and without extreme inclinations $i$ ($20^{\circ} < i < 70^{\circ}$), subtracted from the subset with all of the above and a MIGHTEE-HI measured SNR$>$~7. The legend also gives the median of the absolute difference (MAD) for each set of $\Delta$W50. MAD values tend to range between $\sim$27--42~km\,s$^{-1}$, with higher values found for the \mhi-selected samples. 

\simba\ and COLIBRE have slightly positive inclination-corrected $\Delta$W50 distributions, but with a median absolute difference within 1 standard deviation of 0~km\,s$^{-1}$. The subset distributions have medians even closer to 0~km\,s$^{-1}$. \simbac\ distributions (full and subset) are also consistent with 0, but do on average lie slightly to the other side. This suggests that \simbac\ mock galaxies have a slightly wider distribution of \HI\ on average than MIGHTEE-HI observations from DR1. This could result in e.g. BTFR results differing slightly for samples drawn from a mock sample from \simbac, compared to those from \simba\ or COLIBRE. We emphasise that other effects could still contribute (inclination, velocity dispersion, and the extent of the \HI), which is left to future studies; nonetheless, the inclination-corrected W50 distribution from \simbac\ mock cubes differs from \simba\ and COLIBRE, indicating one or multiple aspects for such cubes differ. 
%Here, we see the overall \simbac\ mocks have a median value close to zero, but the higher SNR galaxies (and hence generally the more massive in \HI\ content) shift to negative $\Delta$W50 values - ergo, a slight trend to wider spectral widths in \simbac\ mock galaxies. We highlight that with redone cubes with better agreement in \mhi\ for \simbac, we expect this to (slightly) shift to the \textit{left} in $\Delta$W50. This would mean that \simbac\ mock galaxies may in truth be slightly wider than MIGHTEE-HI observations; however, this remains to be confirmed. 
%COLIBRE mock cubes have a consistent median value of positive $\Delta$W50 measures - they hence seemingly have slightly more condensed \HI\ distributions than is seen by MIGHTEE-HI observations. We note that here we only consider observed MIGHTEE-HI W50 measures from the higher spectral resolution detections from \citet{Maksymowicz-Maciata2026}, so we cannot attribute any difference to potentially broadened W50 values from the early MIGHTEE-HI catalogues. This suggests that COLIBRE galaxies have a slight yet fundamentally different distribution of \mhi\ than is seen in MIGHTEE-HI. While we also find positive median values for the $\Delta$W50 distributions for \simba\ mock cubes, this is diminished with respect to COLIBRE (medians of $\sim$16 or 6~km\,s$^{-1}$ for \simba, as opposed to  $\sim$37 or 30~km\,s$^{-1}$ for COLIBRE). We also note that there is still a significant spread in values for $\Delta$W50, and so comparisons focused on spectral-line widths may wish to exclude the extreme cases here. 
Extensions of this preliminary analysis into the differences between mock \HI\ samples with observations to other large \HI\ observed/mock surveys, higher-redshift samples (e.g. LADUMA and MIGHTEE-HI studies such as Maksymowicz-Maciata et al., submitted), and as a function of spatial resolution, will be considered in future works, alongside further examinations such as of \HI\ scaling relations (e.g. Deg et al., in prep.). 

\section{Discussion}\label{sec:conclusions}

We present the first set of MockKAT samples, based upon current MIGHTEE-HI detections, through the \simba, \simbac, and COLIBRE simulations. Two different sample selections are investigated; one which mimics the \HI-only selection of surveys such as MIGHTEE-HI (rather than targeted surveys of e.g. stellar-mass selected objects), and one based on both \fhi\ and \ms\ information prior to \mhi\ selection. We show that the overall sample properties of these two selection methods will differ, for instance in regards to their \mhi-\ms\ relations. Therefore, any scientific investigations made with mock samples to be compared to observational results should consider these effects. For example, stacking of the spectral-line signals, when considering subsets such as in stellar mass, may produce different results based on the selection method used \citep[see][]{Pan2025}. The \fhi-\ms\ method broadly reproduces the \mhi\ and \ms\ properties of the input MIGHTEE-HI sample across all three simulations used here, which is not true of the \mhi-only selected method. This may be due to the much larger volumes of the simulation boxes used with respect to the MIGHTEE-HI observations available, probing a greater variety of galaxy environments. Measured properties and mock cubes from both sets of sample selections here, alongside future versions of MockKATS for MIGHTEE-HI and LADUMA, will be made available to interested users.

Mock cubes generated from all three simulation suites, through either selection method, are reliably detected through the {\sc SoFiA} algorithm. All three simulations show good agreement in their \mhi\ masses, relative to their observed MIGHTEE-HI counterparts. W50 spectral-line widths measured from the mock cubes indicate that \simbac\ galaxies have slightly wider line profiles on average than the MIGHTEE-HI population, and the opposite is seen for \simba\ and COLIBRE, albeit all mock sets, especially when considering a higher SNR subset with low/high inclinations excluded, are consistent with MIGHTEE-HI DR1 detections.

Larger mock samples of future releases of MIGHTEE-HI and LADUMA, alongside other \HI\ surveys, will help address the above and other topics. An example is the \HI\ mass-size relation with respect to large mock samples (1000s of galaxies) with WALLABY (Deg et al. in prep). Another example is the baryonic Tully-Fisher relation (BTFR), and whether it evolves with redshift, previously restricted to the last billion years of history \citep{Ponomareva2021,Varasteanu2025}. \citet{Jarvis2025} examined the BTFR with a small sample at $z > 0.25$ with MIGHTEE-HI, but this required an assumption for the amount of molecular gas in large, higher-redshift \HI\ galaxies. As {\sc mochi} is also able to create mock cubes of molecular H$_{\rm 2}$ gas, we can directly examine these topics with COLIBRE and potentially future simulation suites, and see if any redshift evolution seen observationally is also found in simulations. While a redshift evolution in the y-intercept of the BTFR was predicted by \citet{Glowacki2021} through \simba\ mock cubes, these mocks were not matched to LADUMA samples, but rather predictions of the quantity of LADUMA detections. By checking directly against results using mocks of the specific galaxies found by LADUMA, more reliable comparisons can be made. Discrepancies between observations and simulated samples can in turn inform models used in future hydrodynamical simulation models, once physical drivers behind differences are identified. 

Extensions of \HI\ asymmetry studies such as \citet{Glowacki2022b}, \citet{Hank2025}, and \citet{Perron-Cormier2025}, including into the 3D space through the use of the 3DACS (3D Asymmetry in data CubeS) tool \citep{Deg2023}\footnote{\url{https://github.com/NateDeg/3DACS}}, can also be applied to these mock cubes or others made to mimic observations from new radio telescopes (Khurana et al., in prep.; Rambeloson et al., in prep.). We intend to make further MockKAT samples, alongside mock samples for other telescope surveys, available as more data releases with modern radio telescopes are shared with the astronomy community. 

\section*{Acknowledgements}

The authors thank Sarah Blyth for useful discussions on the project, JP Duminy for useful discussions that helped rectify previous issues in creating mock cubes for Simba-C, and Matt Jarvis for useful feedback on earlier versions of the manuscript. 
MG and RD are supported through UK STFC Grant ST/Y001117/1 for this work. MG acknowledges support from the Inter-University Institute for Data Intensive Astronomy (IDIA). IDIA is a partnership of the University of Cape Town, the University of Pretoria and the University of the Western Cape. For the purpose of open access, the author has applied a Creative Commons Attribution (CC BY) licence to any Author Accepted Manuscript version arising from this submission. KS acknowledges support from the Natural Sciences and Engineering Research Council of Canada and the Canada Research Chairs program. KAO acknowledges support by the Royal Society through a Dorothy Hodgkin Fellowship (DHF/R1/231105). KRR acknowledges support from the Development in Africa with Radio Astronomy (DARA) project through an MSc by Research studentship. FH acknowledges funding from the Netherlands Organization for Scientific Research (NWO) through research programme Athena 184.034.002. MB gratefully acknowledges the financial support from the Flemish Fund for Scientific Research (FWO-Vlaanderen) and the South African National Research Foundation (NRF) under their Bilateral Scientific Cooperation program (grant G0G0420N), and the support of networking activities by NRF and the Belgian Science Policy Office (BELSPO), under grant BL/02/SA12 (GALSIMAS). EC acknowledges support from STFC consolidated grant ST/X001075/1. 
GS acknowledge funding from the European Union’s Horizon 2020 research and innovation programme under the Marie Sklodowska-Curie Grant agreement ID No.: 101147719. SLJ acknowledge the support of a UKRI Frontiers Research Grant [EP/X026639/1], which was selected by the European Research Council, and the STFC consolidated grants [ST/S000488/1] and [ST/W000903/1].

We acknowledge the use of the ilifu cloud computing facility – \url{www.ilifu.ac.za}, a partnership between the University of Cape Town, the University of the Western Cape, Stellenbosch University, Sol Plaatje University and the Cape Peninsula University of Technology. The ilifu facility is supported by contributions from the Inter-University Institute for Data Intensive Astronomy (IDIA – a partnership between the University of Cape Town, the University of Pretoria and the University of the Western Cape), the Computational Biology division at UCT and the Data Intensive Research Initiative of South Africa (DIRISA). This work made use of the CARTA (Cube Analysis and Rendering Tool for Astronomy) software (DOI 10.5281/zenodo.3377984 - \url{https://cartavis.github.io}). This work used the DiRAC@Durham facility managed by the Institute for Computational Cosmology on behalf of the STFC DiRAC HPC Facility (www.dirac.ac.uk). The equipment was funded by BEIS capital funding via STFC capital grants ST/P002293/1, ST/R002371/1 and ST/S002502/1, Durham University and STFC operations grant ST/R000832/1. DiRAC is part of the National e-Infrastructure.
%

%%%%%%%%%%%%%%%%%%%%%%%%%%%%%%%%%%%%%%%%%%%%%%%%%%
\section*{Data Availability}

The \simba\ and \simbac\ snapshots used in this work are available through \url{simba.roe.ac.uk} and the ilifu cloud supercomputing system for current users. \simba\ and \simbac\ derived samples and mock spectral-line cubes are available to users on request, and may also be placed on a publicly accessible website at a future date. 

COLIBRE snapshots and derived mock samples and cubes are currently only available through membership of the COLIBRE collaboration. If interested, please contact the authors and the COLIBRE PI.



\bibliographystyle{mnras}
\bibliography{bibliography} % if your bibtex file is called example.bib

%\begin{thebibliography}{99}
%\end{thebibliography}

%%%%%%%%%%%%%%%%%%%%%%%%%%%%%%%%%%%%%%%%%%%%%%%%%%

%%%%%%%%%%%%%%%%% APPENDICES %%%%%%%%%%%%%%%%%%%%%

% Don't change these lines
\bsp	% typesetting comment
\label{lastpage}
\end{document}